\documentclass[aps,prd,10pt,notitlepage,nofootinbib,superscriptaddress]{revtex4-1}

\usepackage{graphicx}
\usepackage{booktabs}
\usepackage{amsmath}
\usepackage{amssymb}
\usepackage[letterpaper,margin=2cm]{geometry}
\usepackage{slashed}

\makeatletter
\long\def\@makecaption#1#2{%
  \par\vskip\abovecaptionskip
  \begingroup
    \small\rmfamily
    \leftskip=0pt\relax
    \rightskip=0pt\relax
    \parfillskip=0pt plus 1fil\relax
    \parindent=0pt\relax
    \noindent\@make@capt@title{#1}{#2}\par
  \endgroup
  \vskip\belowcaptionskip
}
\makeatother

\usepackage[usenames,dvipsnames]{color}
\usepackage[colorlinks=true,citecolor=darkred,urlcolor=darkred, pdfborder={0 0 0}]{hyperref}

\definecolor{darkred}{rgb}{0.6,0,0}

\makeatletter
\renewcommand\paragraph{\@startsection{paragraph}{4}
  {\z@}
  {1.0ex plus 0.5ex minus 0.2ex}
  {-1em}
  {\normalfont\normalsize\bfseries}}
\makeatother

\begin{document}

\title{Probing Dipole Interactions of Heavy Neutral Leptons in Beam-Dump and Forward Experiments}

\author{ShivaSankar K.A.}\email{a-shiva@particle.sci.hokudai.ac.jp}
\affiliation{Department of Physics, Hokkaido University, Sapporo 060-0810, Japan}
\author{Arindam Das}
\email{adas@particle.sci.hokudai.ac.jp}
\affiliation{Institute for Academic Innovation, Hokkaido University,
Sapporo, 060-0817, Japan}
\affiliation{Department of Physics, Hokkaido University, Sapporo 060-0810, Japan}
\author{Sanjoy Mandal}
\email{smandal@kias.re.kr}
\affiliation{Korea Institute for Advanced Study, Seoul 02455, Korea}

\begin{abstract}
Heavy neutral leptons (HNLs) with dipole couplings remain testable at intensity-frontier experiments even when active--sterile mixing is negligible. Existing studies treat active--sterile and sterile--sterile dipole operators separately, overlooking their interplay. We study two HNLs coupled to the Standard Model through dimension-five sterile--sterile and dimension-six active--sterile dipole operators in $\nu$SMEFT. Including two- and three-body meson-decay production, radiative decays ($N_i\to\nu\gamma$, $N_2\to N_1\gamma$), detector geometries, and photon-energy thresholds, we derive the sensitivities of SHiP, NA62 in beam-dump mode, FASER2, and FACET. Competition between the two operators sets the dominant decay channel and lifetime of the heavier HNL, giving distinct single-photon and cascade signatures that depend on $\Lambda$, the HNL masses, and the mass splitting $\delta_N$. For unit Wilson coefficients and masses from $1\,\mathrm{MeV}$ to $4.6\,\mathrm{GeV}$, these experiments probe $\Lambda \simeq 1.0\times10^{6}\,\mathrm{GeV}$ for degenerate HNLs and up to $2.3\times10^{7}\,\mathrm{GeV}$ ($6.8\times10^{7}\,\mathrm{GeV}$) for $\delta_N=0.1$ ($1$). SHiP has the highest reach and broadest mass coverage, while FACET probes the shortest lifetimes. Displaced-photon searches can thus probe dipole-coupled HNLs at PeV scales and above without active--sterile mixing.
\end{abstract}
\maketitle

\section{Introduction}
The observation of neutrino oscillations provides unambiguous evidence that neutrinos are massive~\cite{Kajita:2016cak,McDonald:2016ixn,KamLAND:2002uet,K2K:2002icj}, requiring physics beyond the Standard Model (SM). A minimal extension introduces gauge-singlet right-handed neutrinos~(RHNs) that couple to the SM lepton doublets and Higgs field through Yukawa interactions. Together with Majorana mass terms for the singlet states, these interactions generate light neutrino masses via the seesaw mechanism~\cite{Schechter:1980gr,Minkowski:1977sc,Gell-Mann:1979vob,Mohapatra:1979ia}. The resulting heavy neutral leptons (HNLs), denoted by $N$, have masses that are not fixed by the seesaw mechanism and can lie anywhere from well below to far above the electroweak scale. In particular, HNLs in the MeV--GeV mass range can be produced copiously in light- and heavy-meson decays~\cite{Chun:2019nwi,Mandal:2017tab,Mandal:2016hpr}; because their couplings to the SM are feeble, they are typically long-lived and travel macroscopic distances before decaying, making them prime targets for high-intensity fixed-target and forward facilities~\cite{Drewes:2018gkc,SHiP:2018xqw,Alekhin:2015byh,SHiP:2020vbd,SHiP:2021nfo,Wang:2025esc}.

Most HNL searches rely on interactions induced by active--sterile neutrino mixing. However, this mixing can be strongly suppressed, rendering conventional production and decay channels difficult to probe experimentally. Even in that limit, heavy new physics at a scale $\Lambda$ above the electroweak scale can generate higher-dimensional operators that couple HNLs directly to SM fields. These interactions are described systematically within the neutrino Standard Model Effective Field Theory ($\nu$SMEFT), whose operators up to dimension six were first classified in Ref.~\cite{delAguila:2008ir} and organized into a non-redundant basis in Ref.~\cite{Liao:2016qyd}, and numerous works have since studied various aspects of $\nu$SMEFT~\cite{Mitra:2022nri,Aparici:2009fh,Bhattacharya:2015vja,Li:2021tsq,DeVries:2020jbs,Butterworth:2019iff,Biswas:2024gtr,Chun:2024mus,Beltran:2023nli,Cottin:2022nwp,Beltran:2022ast,Beltran:2021hpq,Cottin:2021lzz,Hirsch:2020klk,Bolton:2025tqw}.

Among the higher-dimensional $\nu$SMEFT interactions, electromagnetic dipole operators couple neutral fermions directly to electroweak gauge bosons. With multiple HNLs, the dimension-five operator $\overline{N_{R}^c}\sigma_{\mu\nu}N_{R} B^{\mu\nu}$ generates a sterile--sterile transition magnetic moment, while dimension-six operators built from the lepton doublet, the Higgs doublet, and $N_R$ induce the active--sterile transition dipole $\overline{\nu_{L}} \sigma_{\mu\nu} N_R F^{\mu\nu}$ after electroweak symmetry breaking. Together, these operators generate $\gamma N_i N_j$ and $\gamma \nu N_i$ vertices that give rise to HNL production and radiative decay channels ($N_i\to\nu\gamma$ and $N_2\to N_1\gamma$) even when active--sterile mixing vanishes~\cite{Vignaroli:2026gnp,Brdar:2020quo,Magill:2018jla,Zhang:2023nxy,Vignaroli:2025pwn,Kling:2022ykt}. Existing studies, however, typically analyze active--sterile and sterile--sterile dipole operators in isolation. Because the dimension-five and dimension-six operators scale differently with $\Lambda$, their simultaneous presence controls the competition between $N_2 \to N_1\gamma$ and $N_2 \to \nu\gamma$, altering the heavier HNL's lifetime and shifting the observable signal between displaced single-photon and cascade-decay topologies.

Such displaced radiative decays can be probed at high-intensity proton beam-dump experiments and far-forward LHC detectors~\cite{Bertuzzo:2024eds,Kling:2018wct,Kling:2021fwx,A:2026srg,KA:2026czk,A:2025ygb,Barducci:2023hzo,Barducci:2022gdv,Jodlowski:2023ohn,Barducci:2024nvd,Gade:2026oeu}, where proton--target or proton--proton collisions yield large fluxes of light and heavy mesons that decay into dipole-coupled HNLs. The observable reach balances production rate against the probability of decay inside the fiducial volume, bounded at low $\Lambda$ by prompt decays before the detector and at high $\Lambda$ by suppressed production and long decay lengths. Depending on which decays occur inside the detector and pass photon-energy thresholds, the channels $N_i\to\nu\gamma$ and $N_2\to N_1\gamma$ produce distinct single-photon or multi-photon signatures.

In this work, we investigate two HNLs coupled to the SM through both dimension-five sterile--sterile and dimension-six active--sterile dipole operators in the limit of negligible active--sterile mixing. We study HNL production from neutral vector, neutral pseudoscalar, and charged pseudoscalar meson decays together with the radiative decays $N_i\to\nu\gamma$ and $N_2\to N_1\gamma$, and combine the resulting kinematic distributions with detector geometries, decay probabilities, and photon-energy thresholds for SHiP~\cite{Alekhin:2015byh,SHiP:2020vbd,SHiP:2021nfo}, NA62 in beam-dump mode~\cite{NA62:2023qyn}, FASER2~\cite{Feng:2017uoz,Feng:2022inv,Anchordoqui:2021ghd}, and FACET~\cite{Cerci:2021nlb}. We show that the competition between the operators governs the dominant decay modes and lifetime of $N_2$ as a function of $\Lambda$, the Wilson coefficients, the HNL masses, and the relative mass splitting $\delta_N=(m_{N_2}-m_{N_1})/m_{N_1}$. Across the MeV--GeV mass range, these experiments probe dipole-portal interactions at PeV scales and above even without active--sterile mixing, with SHiP providing the strongest upper-scale reach and FACET probing the shortest lifetimes.

The remainder of this paper is organized as follows. Section~\ref{sec:framework}
introduces the dipole operators, meson production channels, and HNL decay rates.
Section~\ref{sec:experiments} describes the experimental configurations and
meson fluxes. Section~\ref{sec:signals} defines the displaced-photon event
selection and computes the signal yields. Section~\ref{sec:results} presents
the projected sensitivities, and Sec.~\ref{sec:con} summarizes our findings.

\section{Dipole operators and HNL phenomenology}
\label{sec:framework}
In this section we define the effective interactions governing two dipole-coupled HNLs and compute the production and decay rates that enter our experimental projections. We first write the dimension-five sterile--sterile and dimension-six active--sterile dipole operators before and after electroweak symmetry breaking, and specify our benchmark couplings and parameter space. We then derive the two- and three-body meson-decay rates for single- and pair-HNL production, and finally evaluate the radiative HNL decay widths, lifetimes, and branching fractions that control the displaced-photon topologies.

\subsection{Effective Lagrangian and dipole couplings}
\label{sec:lagrangian}

We consider two Majorana HNLs ($N_1, N_2$) interacting with the SM through dimension-five and dimension-six dipole operators in the $\nu$SMEFT framework, in the limit where active--sterile neutrino mixing is negligible. At dimension five, the sterile--sterile dipole operator is~\cite{Chun:2024mus}
\begin{equation}
-\mathcal{L}^{\rm dipole}_{5}
=\sum_{i,j=1}^{2}\bar\alpha^{ij}_{NB}\,\overline{N^{c}_{Ri}}\,\sigma_{\mu\nu}N_{Rj}\,B^{\mu\nu}+{\rm h.c.}
=2\,\bar\alpha^{21}_{NB}\,\overline{N^{c}_{R2}}\,\sigma_{\mu\nu}N_{R1}\,B^{\mu\nu}+{\rm h.c.},
\qquad \bar\alpha^{ij}_{NB}=\frac{\alpha^{ij}_{NB}}{\Lambda},
\label{eq:dim5unbroken}
\end{equation}
where $\sigma_{\mu\nu}=\frac{i}{2}[\gamma_\mu,\gamma_\nu]$ and $B_{\mu\nu}\equiv\partial_\mu B_\nu-\partial_\nu B_\mu$ is the $U(1)_Y$ field strength tensor. For anticommuting fields, the tensor bilinear is antisymmetric, $\overline{N^{c}_{Ri}}\,\sigma_{\mu\nu}N_{Rj}=-\,\overline{N^{c}_{Rj}}\,\sigma_{\mu\nu}N_{Ri}$, so only the antisymmetric part $\bar\alpha^{21}_{NB}=-\bar\alpha^{12}_{NB}$ contributes; the $(1,2)$ and $(2,1)$ terms add to give the factor of $2$. This operator therefore vanishes for a single Majorana HNL and requires at least two distinct states, leaving $\bar\alpha^{21}_{NB}$ as the sole independent coupling. Writing $N_i=N_{Ri}+N^{c}_{Ri}$ and $B_{\mu\nu}=c_W F_{\mu\nu}-s_W Z_{\mu\nu}$ after electroweak symmetry breaking, Eq.~\eqref{eq:dim5unbroken} becomes
\begin{equation}
-\mathcal{L}^{\rm dipole}_{5}=2\,|\bar\alpha^{21}_{NB}|\,\overline{N_2}\,\sigma_{\mu\nu} (\cos\xi\, \gamma_5 + i\sin\xi ) N_1
\left(c_W F^{\mu\nu}-s_W Z^{\mu\nu}\right), \text{  with  } \bar\alpha^{21}_{NB}=(|\alpha_{NB}^{21}| e^{i\xi})/\Lambda,
\label{eq:dim5}
\end{equation}
where $c_W=\cos\theta_W$ and $s_W=\sin\theta_W$, with $\theta_W$ the weak mixing angle.

At dimension six, the active--sterile dipole operators are~\cite{Vignaroli:2026gnp,Brdar:2020quo,Magill:2018jla,Zhang:2023nxy,Vignaroli:2025pwn}
\begin{equation}
-\mathcal{L}^{\rm dipole}_6 = \bar{L}_\alpha \left( \bar{d}_\mathcal{W}^{\,\alpha i}\, W^a_{\mu\nu}\tau^a
  + \bar{d}_\mathcal{B}^{\,\alpha i}\, B_{\mu\nu} \right) \tilde{H}\, \sigma^{\mu\nu} N_{R i} + {\rm h.c.},
\qquad \bar{d}^{\,\alpha i}_{\mathcal{W}(\mathcal{B})} = \frac{d^{\,\alpha i}_{\mathcal{W}(\mathcal{B})}}{\Lambda^2},
\label{eq:dim6unbroken}
\end{equation}
where $\tilde{H}=i\sigma_2H^*$, $\tau^a=\sigma^a/2$ with Pauli matrices $\sigma^a$, and $W_{\mu \nu}^a\equiv\partial_\mu W_\nu^a-\partial_\nu W_\mu^a + g \varepsilon^{abc} W_\mu^b W_\nu^c$ is the ${\rm SU}(2)_L$ field strength tensor. Once the Higgs field acquires its vacuum expectation value $\langle H \rangle = v/\sqrt{2}$, we obtain
\begin{equation}
-\mathcal{L}^{\rm dipole}_6 \supset d_W^{\alpha i}\, \bar{\ell}_{L\alpha} W^-_{\mu\nu}\sigma^{\mu\nu} N_{R i}
 + \bar{\nu}_{L\alpha}\left( d_\gamma^{\alpha i} F_{\mu\nu} + d_Z^{\alpha i} Z_{\mu\nu}\right)\sigma^{\mu\nu} N_{R i} + {\rm h.c.},
\label{eq:dim6}
\end{equation}
with broken-phase couplings
\begin{equation}
d_\gamma^{\alpha i} = \frac{v}{\sqrt{2}}\left(\bar{d}_\mathcal{B}^{\,\alpha i} c_W + \frac{\bar{d}_\mathcal{W}^{\,\alpha i}}{2} s_W\right),\qquad
d_Z^{\alpha i} = \frac{v}{\sqrt{2}}\left(\frac{\bar{d}_\mathcal{W}^{\,\alpha i}}{2} c_W - \bar{d}_\mathcal{B}^{\,\alpha i} s_W\right),\qquad
d_W^{\alpha i} = \frac{v}{2}\,\bar{d}_\mathcal{W}^{\,\alpha i}.
\label{eq:broken_couplings}
\end{equation}
Here $\alpha = e,\mu,\tau$ labels lepton flavor and $i = 1,2$ labels the HNL mass eigenstates, so $d^{\alpha i}_{\mathcal{W},\mathcal{B}}$ and $d^{\alpha i}_{\gamma,Z,W}$ form $3\times 2$ matrices, with the three broken-phase couplings fixed by the two unbroken-phase coefficients $d_{\mathcal{W}}^{\alpha i}$ and $d_{\mathcal{B}}^{\alpha i}$.

To focus on the interplay between the two operators, we adopt a benchmark with real, unit Wilson coefficients: we take $\xi = 0$ and $|\alpha_{NB}^{21}| = 1$, assume coupling to a single lepton flavor,
\begin{equation}
d^{\alpha i}_{\mathcal{W},\mathcal{B}} = \delta_{\alpha \mu}\, d^{\,i}_{\mathcal{W},\mathcal{B}}, \qquad d^{\,1}_{\mathcal{W},\mathcal{B}} = d^{\,2}_{\mathcal{W},\mathcal{B}} = 1,
\label{eq:flavor_benchmark}
\end{equation}
and drop the flavor and HNL indices below, writing $d_{\gamma,Z,W} \equiv d_{\gamma,Z,W}^{\mu i}$.\footnote{For concreteness, we consider couplings exclusively to the muon flavor. We have verified, however, that our results remain largely unchanged when couplings to other lepton flavors are considered.} For a fixed lepton flavor, the phenomenology is then governed by three continuous parameters,
\begin{equation}
\{m_{N_1},\Lambda,\delta_N\},\qquad
\delta_N\equiv\frac{m_{N_2}-m_{N_1}}{m_{N_1}}\geq 0,\qquad
m_{N_2}=m_{N_1}(1+\delta_N).
\label{eq:params}
\end{equation}
Crucially, the sterile--sterile coupling scales as $\Lambda^{-1}$, whereas the active--sterile couplings scale as $v\Lambda^{-2}$. This difference in $\Lambda$ dependence controls the relative production rates, radiative branching fractions, and HNL lifetimes analyzed below.

Finally, we neglect the $Z$- and $W$-boson dipole interactions throughout our analysis. For $Z$-mediated production and decay in the MeV--GeV mass range, on-shell $Z$ production is kinematically forbidden and off-shell $Z$ exchange is suppressed by $m_M^2/m_Z^2$ or $m_N^2/m_Z^2$. For $d_W$, HNL decays proceed only through off-shell $W$ exchange---for instance, $N_i\to\ell\rho$ or $N_i\to\ell\ell'\nu$ (the two-body mode $N_i\to\ell\pi$ vanishes identically because the pseudoscalar current is proportional to $p_\pi^\mu$ and $p_\pi^\mu \sigma_{\mu\nu} p_\pi^\nu = 0$)---whose rates relative to $N_i\to\nu\gamma$ are suppressed by $\lesssim 10^{-8}$ for $m_N \lesssim 4.6\,\mathrm{GeV}$. For the same reason, $d_W$ does not induce $P^\pm\to\ell^\pm N_i$. In $P^\pm\to\ell^\pm\gamma N_i$, $d_W$ enters at the same order in $G_F$ as the $d_\gamma$ amplitude in Eq.~\eqref{eq:PgammalN} below, and we neglect it: this single-HNL mode is subdominant to pair production.

In weakly coupled gauge-theory UV completions, both dipole operators arise only at loop level~\cite{Arzt:1994gp,Craig:2019wmo}; for the sterile--sterile operator see also Refs.~\cite{Aparici:2009fh,Aparici:2009oua}. Their Wilson coefficients then carry a loop factor $\sim 1/(16\pi^2)$, times gauge and Yukawa couplings. In strongly coupled completions, $\mathcal{O}(1)$ coefficients are natural~\cite{Manohar:1983md,Georgi:1992dw}. We set both coefficients to unity, so that $\Lambda$ is the effective scale of the operators rather than the mass of the UV states. For a weakly coupled completion with a common heavy mass $M$, this gives $M\sim\Lambda/(16\pi^2)$ for the dimension-five and $M\sim\Lambda/(4\pi)$ for the dimension-six operator. Equivalently, the sterile--sterile coupling would be suppressed by a further factor $\sim 4\pi$ relative to our benchmark.

\subsection{HNL production in meson decays}
\begin{figure}[tbp]
\centering
\includegraphics[width=0.3\linewidth]{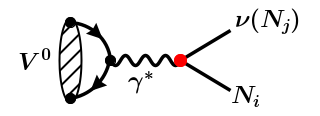}
\includegraphics[width=0.3\linewidth]{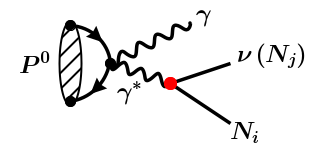}
\includegraphics[width=0.3\linewidth]{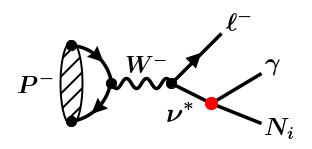}
\caption{HNL production in meson decays through the dipole operators: $V^0\to N_1N_2$ (left), $P^0\to\gamma N_1N_2$ (middle), and $P^\pm\to\ell^\pm\gamma N$ (right).}
\label{fig:meson}
\end{figure}

At proton beam-dump and far-forward experiments, the large fluxes of light and heavy mesons produce HNLs through the dipole interactions in Eqs.~\eqref{eq:dim5} and~\eqref{eq:dim6}. We focus on three classes of processes, illustrated in Fig.~\ref{fig:meson}: two-body decays of neutral vector mesons, three-body decays of neutral pseudoscalar mesons, and charged pseudoscalar mesons. Neutral vector and neutral pseudoscalar mesons produce either a single HNL accompanied by an active neutrino or an $N_1 N_2$ pair, whereas the charged pseudoscalar channel produces a single HNL through the active--sterile dipole. At fixed masses, the single- and pair-production rates therefore scale as $\Lambda^{-4}$ and $\Lambda^{-2}$, respectively.
\subsubsection{Two-body decays of neutral vector mesons}
Neutral vector mesons, $V^0=\rho^0,\omega,\phi,J/\psi,\Upsilon(1S)$, undergo the two-body decays $V^0\to\nu N_i$ and $V^0\to N_1N_2$ as shown in the first panel of Fig.~\ref{fig:meson}. These processes proceed via an off-shell virtual photon provided that the final states are kinematically accessible. The decay width for single HNL production is~\cite{Kang:2025yep}
\begin{equation}
 \Gamma\left(V^0 \to \nu N\right) = \frac{f_V^2 m_V}{12\pi}
 e^2 Q_q^2 \left|d_\gamma\right|^2
 \left(1-\frac{m_N^2}{m_V^2}\right) \left(1+\frac{m_N^2}{m_V^2}-2\frac{m_N^4}{m_V^4}\right)\,,
 \label{eq:GammaV0nuNDir}
\end{equation}
obtained from $\langle 0 | \overline{q} \gamma^\mu q | V^0(p,\epsilon) \rangle = i f_V m_V \epsilon^\mu$, where $m_V$, $f_V$, and $\epsilon^\mu$ are the mass, decay constant, and polarization vector of $V^0$, $e$ the elementary charge, and $Q_q$ the electric charge (in units of $e$) of the quark $q$ composing $V^0 \sim q \overline{q}$.
We extract $Q_q f_V$ directly from the measured leptonic width $\Gamma(V^0 \to e^+e^-) = 4\pi \alpha^2 Q_q^2 f_V^2 / (3 m_V)$~\cite{ParticleDataGroup:2024cfk}, with $\alpha = e^2/(4\pi)$. Equation~\eqref{eq:GammaV0nuNDir} gives the width for a single neutrino chirality ($V^0 \to \nu N_i$); because $N_i$ is Majorana, $\nu N_i$ and $\bar\nu N_i$ contribute equally, giving a total single-HNL rate of $2\,\Gamma(V^0 \to \nu N_i)$.

For pair production, $V^0 \to N_1 N_2$, the partial decay width is
\begin{align}
\begin{aligned}
\Gamma(V^0 \to N_1 N_2) & = \frac{2|\alpha_{NB}^{21}|^2}{\Lambda^2}\frac{(c_W\, Q_q\, e\, f_V)^2 m_V}{3\pi} \left(1-\frac{(m_{N_2} - m_{N_1})^2}{m_V^2} \right)^{1/2}\left(1-\frac{(m_{N_2} + m_{N_1})^2}{m_V^2} \right)^{1/2} \\
& \qquad \qquad \left(1 + \frac{m_{N_1}^2 + m_{N_2}^2- 6 m_{N_1} m_{N_2} \cos(2\xi)}{m_V^2} -  2 \frac{(m_{N_2}^2 - m_{N_1}^2)^2}{m_V^4} \right) ,
\end{aligned}
\end{align}
where $\xi$ is the CP phase of $\alpha_{NB}^{21}$ defined in Eq.~\eqref{eq:dim5} ($\xi=0$ in our work). The decays $V^0\to N_1 N_1$ and $V^0\to N_2N_2$ are forbidden because the diagonal Majorana tensor dipole vanishes. Kinematically, pair production requires $m_{N_1} + m_{N_2} < m_V$, whereas single production requires $m_{N_i} < m_V$.

\subsubsection{Three-body decays of neutral pseudoscalar mesons}
Neutral pseudoscalar mesons, $P^0=\pi^0,\eta,\eta'$, decay into two photons through the electromagnetic chiral anomaly. When one photon is off shell, the same $P^0\gamma\gamma^*$ vertex enables HNL production, as shown in the middle panel of Fig.~\ref{fig:meson}. Through the corresponding dipole interaction, the virtual photon converts into either an active--sterile pair, yielding $P^0\to\gamma\nu N_i$, or a sterile--sterile pair, yielding $P^0\to\gamma N_1N_2$~\cite{Magill:2018jla,Barducci:2023hzo,Kang:2025yep}.
The amplitude for $P^0\to\gamma\gamma^*\to\gamma\nu N$ is
\begin{equation}
i\mathcal{M}\left(P^0 \to \gamma \nu N\right) =
\frac{e^2}{2\pi^2} \frac{d_\gamma}{F_P} \epsilon_\mu^\ast \epsilon^{\mu\nu\alpha\beta}
\frac{g_{\nu\sigma}}{q^2}
p_{2\alpha} q_\beta q_\rho
\left[\overline{u_\nu} \sigma^{\rho\sigma} P_R v_N\right]\,,
\end{equation}
where $F_P$ is the neutral-meson decay constant in the anomaly normalization ($F_\pi\simeq92\,\mathrm{MeV}$), $\epsilon_\mu^\ast$ is the outgoing photon polarization vector, $P_R=(1+\gamma_5)/2$, $p_1$ ($p_2$) is the momentum of the parent meson (outgoing photon), and $q \equiv p_1 - p_2$ is the momentum of the virtual photon. The squared amplitude reads
\begin{equation}
 \left|\mathcal{M}\left(P^0 \to \gamma \nu N\right)\right|^2 = \frac{e^4}{32\pi^4}
\frac{\left|d_\gamma\right|^2}{F_P^2}
 \frac{\left(q^2-m_P^2\right)^2 \left(q^2-m_N^2\right)}{q^4}
 \left[q^2+3m_N^2-\left(q^2-m_N^2\right) \cos2\theta\right]\, ,
\end{equation}
where $m_P$ is the parent-meson mass and $\theta$ is the angle between $N$ and the outgoing photon in the rest frame of the virtual photon. The differential decay rate is then
\begin{equation}
\frac{d\Gamma\left(P^0 \to \gamma \nu N\right)}{dq^2\,d\cos\theta} = \frac{1}{512\pi^3 m_P}
 \left(1-\frac{q^2}{m_P^2}\right)
 \left(1-\frac{m_N^2}{q^2}\right)
 \left|\mathcal{M}\left(P^0 \to \gamma \nu N\right)\right|^2\,.
\end{equation}
The total decay rate follows from integrating over $q^2 \in [m_N^2,m_P^2]$ and $\cos\theta \in [-1,1]$.
To avoid relying on the anomaly prediction for $\eta$ and $\eta'$, whose mixing it does not capture, we use $\Gamma(P^0\to\gamma\gamma)=\alpha^2m_P^3/(64\pi^3 F_P^2)$ to eliminate $F_P$ in favor of the measured two-photon width~\cite{ParticleDataGroup:2024cfk}. The differential branching fraction for a single final state $\gamma\nu N$ becomes
\begin{equation}
\frac{d{\rm BR}(P^0\to\gamma\nu N)}{dq^2\,d\cos\theta}={\rm BR}(P^0\to\gamma\gamma)\,
\frac{|d_\gamma|^2\left(m_P^2-q^2\right)^3\left(q^2-m_N^2\right)^2}{8\pi^2m_P^6q^6}
\left[q^2+m_N^2-\left(q^2-m_N^2\right)\cos^2\theta\right].
\end{equation}
Summing over both $\gamma\nu N$ and $\gamma\bar\nu N$ for Majorana $N$ multiplies this rate by two.
For the sterile--sterile channel, the virtual photon converts into an $N_1N_2$ pair through the transition dipole. Using the same two-photon normalization, we obtain
\begin{align}
\frac{d{\rm BR}(P^0 \to \gamma N_1 N_2)}{dq^2\, d\cos\theta} & = {\rm BR}(P^0\to \gamma \gamma)\,\frac{|\alpha_{NB}^{21}|^2 c_W^2}{\Lambda^2} \frac{\left(m_P^2-q^2\right)^3 \sqrt{\lambda\left(q^2,m_{N_1}^2,m_{N_2}^2\right)} }{\pi^2 m_P^6 q^6} \nonumber\\
&\times\left[q^4-4 q^2 m_{N_1} m_{N_2} \cos 2\xi - (m_{N_1}^2+m_{N_2}^2)^2 + 4 m_{N_1}^2 m_{N_2}^2 -\lambda\left(q^2,m_{N_1}^2,m_{N_2}^2\right)\cos^2\theta \right],
\end{align}
where $\lambda(x,y,z)\equiv(x-y-z)^2-4yz$ is the K\"all\'en function, $q^2$ is the invariant mass squared of the $N_1 N_2$ pair, and $\theta$ is the angle between $N_2$ and the photon in the rest frame of the virtual photon. The integration domain is $q^2\in[(m_{N_1}+m_{N_2})^2,m_P^2]$ and $\cos\theta\in[-1,1]$.

\subsubsection{Three-body decays of charged pseudoscalar mesons}
Charged pseudoscalar mesons, $P^\pm=\pi^\pm,K^\pm,D^\pm,D_s^\pm,B^\pm$, provide an additional production channel through $P^\pm\to\ell^\pm\gamma N_i$, as shown in the right panel of Fig.~\ref{fig:meson}. Here the parent meson decays through the SM charged-current interaction into a charged lepton and a virtual neutrino, which then converts into an HNL and a photon via the active--sterile dipole coupling. The corresponding amplitude is
\begin{equation}
 i\mathcal{M}\left(P^- \to \gamma \ell^- N\right) = i 2\sqrt{2} G_F V_{ij} f_P d_\gamma
 \frac{1}{q^2} k_{1\alpha} \epsilon_\beta^\ast
 \left[\overline{u_\ell} \slashed{p}_1 \slashed{q} \sigma^{\alpha\beta} P_R v_N\right]\,,
 \label{eq:PgammalN}
\end{equation}
where $G_F$ is the Fermi constant, $V_{ij}$ is the CKM matrix element for $P^- \sim \overline{u_i} d_j$, and $f_P$ is the charged-meson decay constant ($f_\pi\simeq130\,\mathrm{MeV}$), defined through $\langle0|\overline{u_i} \gamma^\mu \gamma_5 d_j|P^-(p_1)\rangle = i f_P p_1^\mu$. Here $p_1$ and $p_2$ are the momenta of the parent meson and charged lepton (of mass $m_\ell$), $q \equiv p_1-p_2$ is the momentum of the virtual neutrino, and $k_1$ ($\epsilon_\beta^\ast$) is the momentum (polarization vector) of the outgoing photon.
Expressing the scalar products in terms of the angle $\theta$ between $N$ and the charged lepton in the rest frame of the virtual neutrino, we obtain
\begin{align}
 \left|\mathcal{M}\left(P^- \to \gamma \ell^- N\right)\right|^2 &= 8 G_F^2 \left|V_{ij}\right|^2 f_P^2 \left|d_\gamma\right|^2
 \frac{\left(q^2-m_N^2\right)^2}{q^4} \bigg[q^2\left(m_P^2-q^2\right)+\left(2q^2+m_P^2\right)m_{\ell}^2 \nonumber \\
 &\phantom{{}={}}-m_{\ell}^4+\left(q^2-m_{\ell}^2\right)\sqrt{\lambda\left(q^2,m_P^2,m_{\ell}^2\right)}\cos\theta\bigg]\,.
\end{align}
The differential decay rate is then
\begin{equation}
 \frac{d\Gamma\left(P^- \to \gamma \ell^- N\right)}{dq^2\,d\cos\theta} = \frac{\sqrt{\lambda\left(q^2,m_P^2,m_{\ell}^2\right)}}{512\pi^3 m_P^3} \left(1-\frac{m_N^2}{q^2}\right)
 \left|\mathcal{M}\left(P^- \to \gamma \ell^- N\right)\right|^2\,.
\end{equation}
The total decay rate follows from integrating over $q^2 \in [m_N^2,(m_P-m_{\ell})^2]$ and $\cos\theta \in [-1,1]$. There is no Majorana factor of two in $P^-\to\gamma\ell^-N$. The charge-conjugate decay $P^+\to\gamma\ell^+N$ has the same rate, and both $P^+$ and $P^-$ are included in our event yields.

\subsection{Radiative HNL decays}
After production, the HNLs propagate and decay through the same dipole interactions. Equations~\eqref{eq:dim5} and~\eqref{eq:dim6} induce the radiative channels $N_i\to\nu\gamma$ and $N_2\to N_1\gamma$. For $m_{N_2}>m_{N_1}$, the heavier state can decay through either dipole operator, whereas the lighter state decays only through the active--sterile dipole. The corresponding partial widths are
\begin{align}
 \Gamma(N_2\to N_1\gamma) &= \frac{2 c_W^2 |\bar{\alpha}_{NB}^{21}|^2}{\pi m_{N_2}^3} (m_{N_2}^2 - m_{N_1}^2 )^3,\nonumber\\
 &=
\frac{2c_W^2|\bar{\alpha}_{NB}^{21}|^2}{\pi}
m_{N_1}^3
\frac{\delta_N^3(2+\delta_N)^3}
{(1+\delta_N)^3},\label{eq:N2toN1}\\
 \Gamma(N_i\to\nu\gamma) & = \frac{ |d_{\gamma}|^2 m_{N_i}^3}{2\pi}.
 \label{eq:Ni}
\end{align}
The active-neutrino flavor is implicit in Eq.~\eqref{eq:Ni}, which already includes the Majorana factor of two from summing $N_i\to\nu\gamma$ and $N_i\to\bar\nu\gamma$. Three-body decays through an off-shell photon, such as $N_i\to\nu e^+e^-$ and $N_2\to N_1 e^+e^-$, are suppressed relative to the corresponding radiative widths over the mass range studied here and are neglected in $\Gamma_{N_i}$. Within the radiative approximation, the total widths and branching fractions are
\begin{align}
&\Gamma_{N_1}\simeq\Gamma(N_1\to\nu\gamma),\quad
\Gamma_{N_2}\simeq\Gamma(N_2\to\nu\gamma)+\Gamma(N_2\to N_1\gamma),\\
&\mathrm{BR}(N_2\to N_1\gamma)=\frac{R_\gamma}{1+R_\gamma},\qquad
\mathrm{BR}(N_2\to\nu\gamma)=\frac{1}{1+R_\gamma},
\end{align}
where $R_\gamma\equiv\Gamma(N_2\to N_1\gamma)/\Gamma(N_2\to\nu\gamma)$ and $\mathrm{BR}(N_1\to\nu\gamma)\simeq1$.
For the benchmark coefficients adopted above ($|\alpha_{NB}^{21}|=d_\mathcal{B}=d_\mathcal{W}=1$), the ratio of partial widths is independent of $m_{N_1}$ and takes the simple form
\begin{equation}
 R_\gamma=\frac{8c_W^2\Lambda^2}{v^2(c_W+s_W/2)^2}
 \left[1-\frac{1}{(1+\delta_N)^2}\right]^3.
\end{equation}
Thus, for fixed $\Lambda$, the transition width is suppressed as $R_\gamma\propto\delta_N^3$ for $\delta_N\ll1$. At fixed nonzero splitting, $R_\gamma\propto\Lambda^2$, since the dimension-six decay width decreases more rapidly with $\Lambda$ than the dimension-five width. In the exactly degenerate limit, the transition is kinematically forbidden, independently of $\Lambda$.

\begin{figure}[tbp]
    \centering
\includegraphics[width=0.45\linewidth]{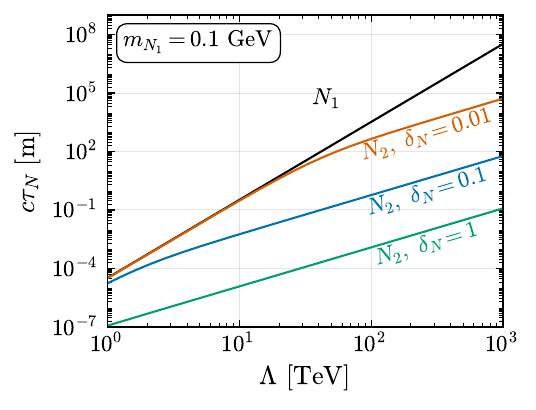}~~~~~~
\includegraphics[width=0.45\linewidth]{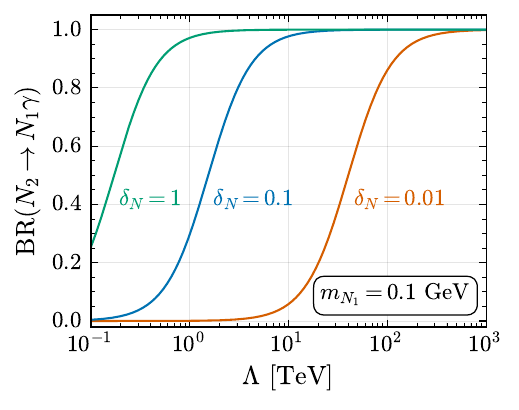}
\caption{Proper decay lengths~(left panel) and radiative branching fraction~(right panel) of the HNLs as functions of the cutoff scale $\Lambda$, for
$m_{N_1}=0.1\,\mathrm{GeV}$ and $|\alpha_{NB}^{21}|=d_\mathcal{B}=d_\mathcal{W}=1$.
The black curve is $c\tau_{N_1}$. The colored curves show $c\tau_{N_2}$
on the left and $\mathrm{BR}(N_2\to N_1\gamma)$ on the right. Orange, blue,
and green correspond to
$\delta_N=0.01$, $0.1$, and $1$, respectively.
Larger mass splittings enhance the $N_2\to N_1\gamma$ width, shortening
the $N_2$ proper decay length at fixed $\Lambda$.}
\label{fig:BR}
\end{figure}

The left panel of Fig.~\ref{fig:BR} illustrates the resulting proper decay lengths for $m_{N_1}=0.1\,\mathrm{GeV}$ and $\delta_N=0.01,0.1,1$. The lighter state exhibits the characteristic scaling $c\tau_{N_1}\propto\Lambda^4$. When the active--sterile decay dominates, the heavier state follows the same scaling, with a shorter lifetime due to its larger mass. Once the sterile--sterile transition becomes dominant, the scaling changes to $c\tau_{N_2}\propto\Lambda^2$. Increasing the mass splitting enhances the transition width and reduces the heavier-state lifetime at fixed $\Lambda$.
The right panel of Fig.~\ref{fig:BR} displays the corresponding transition branching fraction. The crossover between the two dominant decay modes occurs at $R_\gamma=1$, or equivalently at
\begin{equation}
 \Lambda_{\rm cross}=\frac{v|c_W+s_W/2|}{\sqrt{8}\,c_W}
 \left[1-\frac{1}{(1+\delta_N)^2}\right]^{-3/2},
\end{equation}
which depends only on $\delta_N$ and not on $m_{N_1}$.
In the small-splitting regime, $\Lambda_{\rm cross}\propto\delta_N^{-3/2}$. This explains why even a small but nonzero splitting can yield a dominant sterile--sterile transition at sufficiently large $\Lambda$.

The interplay between the two operators has direct implications for the experimental signatures. Single HNL production followed by $N_i\to\nu\gamma$ gives a direct radiative signal, while pair production and the cascade $N_2\to N_1\gamma$, followed by $N_1\to\nu\gamma$, can yield multiple photons. The photon energy in the rest frame of the heavier HNL is
\begin{equation}
 E_\gamma^*=\frac{m_{N_2}^2-m_{N_1}^2}{2m_{N_2}}
 =\frac{m_{N_1}\delta_N(2+\delta_N)}{2(1+\delta_N)}.
\end{equation}
For $\delta_N\ll1$, this reduces to $E_\gamma^*\simeq m_{N_1}\delta_N$. A dominant transition branching fraction therefore does not necessarily imply an observable transition photon: its energy in the laboratory frame, the HNL boost, the locations of the successive decays, and the detector acceptance must all be taken into account. These considerations motivate the displaced-photon event classification and signal-yield calculation developed in Sec.~\ref{sec:signals}.
\section{Experimental configurations and meson fluxes}
\label{sec:experiments}
The sensitivity to the dipole interactions in Sec.~\ref{sec:framework} depends on the parent-meson flux, the HNL energy and angular distributions, the decay probability inside the fiducial volume, and the photon acceptance. Proton beam-dump facilities benefit from large integrated exposures and abundant light-meson production, whereas far-forward LHC detectors exploit enhanced heavy-flavor production and large forward boosts. We compare these two regimes using SHiP and NA62 in beam-dump mode at the CERN SPS alongside FASER2 and FACET at the HL-LHC. Below, we specify the detector configurations and meson fluxes and quantify the resulting HNL yields prior to imposing the decay and photon-selection requirements of Sec.~\ref{sec:signals}.
\subsection{Detector configurations}
\begin{figure}[tbp]
    \centering
    \includegraphics[width=\linewidth]{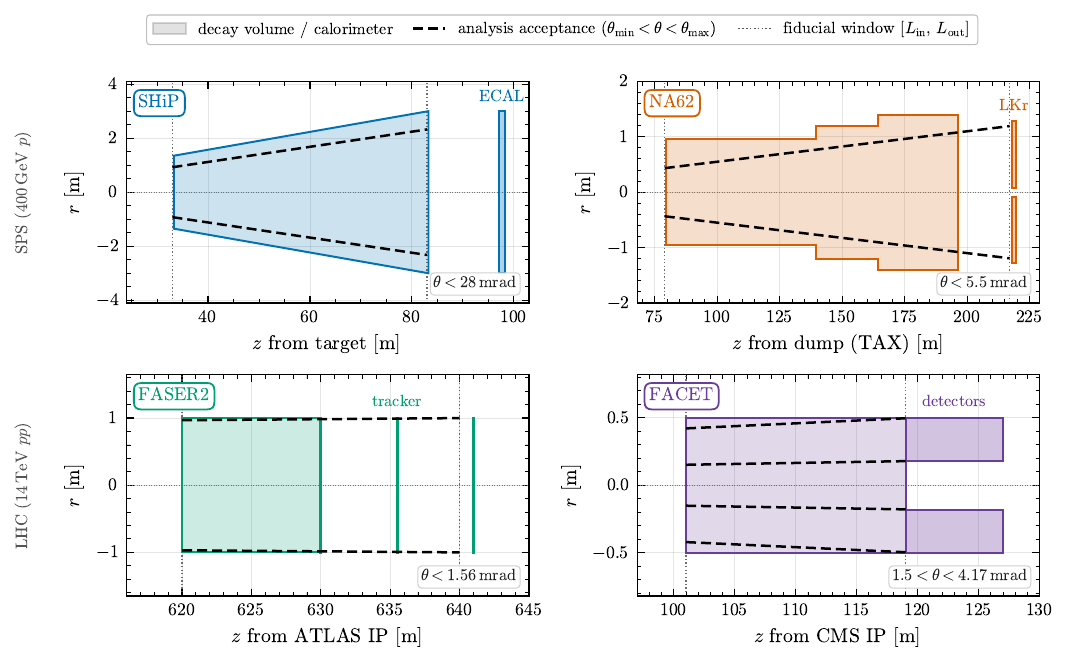}
    \caption{Side-view schematics of the four detector geometries (shaded decay volumes and calorimeters) overlaid with the projective acceptance cones used in our analysis (black dashed) within the fiducial windows $[L_{\rm in},L_{\rm out}]$ (dotted vertical lines) of Table~\ref{tab:detectors}. For SHiP, the outer vertical half-width ($|y|$ expanding from $1.35$ to $3.0\,\mathrm{m}$) is shown; the equivalent conical acceptance $\theta_{\rm HNL}<28\,\mathrm{mrad}$ lies between the vessel's horizontal and vertical half-widths. For NA62 and FACET, the cones project from the dump or interaction point to the downstream calorimeter face, so they lie inside the wider upstream vacuum vessels.}
    \label{fig:detectors}
\end{figure}

For each experiment, we characterize the fiducial decay region by its longitudinal boundaries, $L_{\rm in}$ and $L_{\rm out}$, measured from the nominal production point, together with an approximate polar-angle acceptance for the HNL momentum. This provides a simplified geometric selection rather than a full detector-response simulation. The photon-energy threshold, $E_\gamma^{\rm thr}$, is applied separately to the radiative decay products. All benchmark inputs are summarized in Table~\ref{tab:detectors}, and the four detector geometries are illustrated schematically in Fig.~\ref{fig:detectors}.
\paragraph{SHiP.}
The Search for Hidden Particles (SHiP) experiment~\cite{Alekhin:2015byh,SHiP:2020vbd,SHiP:2021nfo} is a high-intensity proton beam-dump facility at the CERN SPS. A $400\,\mathrm{GeV}$ proton beam incident on a dense target produces a large flux of secondary hadrons whose rare decays produce feebly interacting particles, while a hadron absorber and an active magnetic muon shield suppress SM backgrounds entering the downstream decay volume. We follow the ECN3 configuration~\cite{ship,SHiP:2025ows} as implemented in Ref.~\cite{Barducci:2024nvd}, assuming an integrated exposure of $6\times10^{20}$ protons on target (POT)~\cite{SHiP:2025ows}. The fiducial volume extends from $L_{\rm in}=33\,\mathrm{m}$ to $L_{\rm out}=83\,\mathrm{m}$, with transverse dimensions expanding from approximately $1.0\times2.7\,\mathrm{m}^2$ at the entrance to $4\times6\,\mathrm{m}^2$ at the downstream end. We approximate this geometry by a conical acceptance $\theta_{\rm HNL}<28\,\mathrm{mrad}$~\cite{Barducci:2024nvd} and impose a photon-energy threshold of $1\,\mathrm{GeV}$~\cite{Barducci:2022gdv,Barducci:2024nvd}. The SHiP target is a cylinder of $250\,\mathrm{mm}$ diameter and $1445\,\mathrm{mm}$ length, made of 13 blocks of molybdenum alloy (TZM), followed by 5 tantalum-clad tungsten blocks, totaling about 12 nuclear interaction lengths~\cite{SHiP:2021nfo,ship}. For meson production we simulate, following Ref.~\cite{Blinov:2025aha}, a uniform $60\,\mathrm{cm}$ molybdenum cylinder of radius $12.5\,\mathrm{cm}$ ($\approx 4$ interaction lengths). The wide angular coverage and short baseline are well suited to HNLs with moderate boosts and decay lengths.

\paragraph{NA62.}
Although primarily designed to measure rare kaon decays, NA62 can operate in beam-dump mode to search for long-lived particles~\cite{NA62:2023qyn}. In this configuration, the $400\,\mathrm{GeV}$ SPS proton beam impinges on a dump of $800\,\mathrm{mm}$ of copper followed by $2400\,\mathrm{mm}$ of iron, corresponding to 19.6 nuclear interaction lengths~\cite{NA62:2023qyn}. Following Ref.~\cite{Barducci:2024nvd}, we adopt a longitudinal decay window of $79$--$217\,\mathrm{m}$, bounded downstream by the liquid krypton electromagnetic calorimeter (LKr). Its transverse radius of approximately $1.2\,\mathrm{m}$ motivates the angular selection $\theta_{\rm HNL}<\arctan(1.2/217)\simeq5.5\,\mathrm{mrad}$, which approximates the acceptance for boosted HNLs whose decay products follow the parent direction. We assume an exposure of $10^{18}$ POT and require $E_\gamma>1\,\mathrm{GeV}$~\cite{Barducci:2024nvd}.
\paragraph{FASER2.}
FASER2~\cite{Feng:2017uoz,Feng:2022inv,Anchordoqui:2021ghd} is a proposed far-forward detector for the HL-LHC located along the collision axis downstream of the ATLAS interaction point. We adopt the benchmark longitudinal interval $620$--$640\,\mathrm{m}$ and a transverse radius of approximately $1\,\mathrm{m}$---i.e., the $10\,\mathrm{m}$-long decay volume of the FPF baseline~\cite[Table~3.1]{Feng:2022inv} followed by $10\,\mathrm{m}$ of tracking, as in Ref.~\cite{Barducci:2024nvd}---corresponding to $\theta_{\rm HNL}<1/640\simeq1.56\,\mathrm{mrad}$. This narrow angular coverage selects highly boosted HNLs produced in forward meson decays. We assume $pp$ collisions at $\sqrt{s}=14\,\mathrm{TeV}$, an integrated luminosity of $3\,\mathrm{ab}^{-1}$, and a photon-energy threshold of $100\,\mathrm{GeV}$~\cite{Barducci:2022gdv,Jodlowski:2020vhr}.
\paragraph{FACET.}
The Forward-Aperture CMS ExTension (FACET)~\cite{Cerci:2021nlb} is a proposed detector downstream of the CMS interaction point, with an evacuated decay region extending from $101$--$119\,\mathrm{m}$ and a nominal polar-angle coverage of $1<\theta<4\,\mathrm{mrad}$. Unlike FASER2, FACET does not cover the collision axis itself. Following the fiducial calorimeter cut $18<R<50\,\mathrm{cm}$ at $z=120\,\mathrm{m}$ in Ref.~\cite{Cerci:2021nlb}, we impose $1.5<\theta_{\rm HNL}<4.17\,\mathrm{mrad}$. Its shorter baseline and off-axis acceptance provide sensitivity to shorter HNL lifetimes and larger transverse momenta than FASER2. We assume the same $\sqrt{s}=14\,\mathrm{TeV}$ collision energy and $3\,\mathrm{ab}^{-1}$ integrated luminosity as for FASER2. Because FACET does not yet specify a fixed photon-energy threshold (its calorimeter is designed to measure showers above a tunable threshold around $10\,\mathrm{GeV}$), we adopt the same conservative $E_\gamma^{\rm thr}=100\,\mathrm{GeV}$ threshold as for FASER2. Note that the FACET sensitivity studies in Ref.~\cite{Cerci:2021nlb} consider decays to at least two charged particles or photons; a single-photon search would rely on calorimeter pointing ($\sigma_\theta/\theta\sim2.5\%$), and its backgrounds have not yet been studied.
\begin{table}[tbp]
\centering
\renewcommand{\arraystretch}{1.25}
\begin{ruledtabular}
\begin{tabular}{lccccc}
Experiment & $L_{\rm in}$ [m] & $L_{\rm out}$ [m] & $\theta$ [mrad] &
Exposure & $E_\gamma^{\rm thr}$ [GeV] \\
\colrule
SHiP & 33 & 83 & $<28$ & $6\times10^{20}$ POT & 1 \\
NA62 & 79 & 217 & $<5.5$ & $10^{18}$ POT & 1 \\
FASER2 & 620 & 640 & $<1.56$ & $3\,\mathrm{ab}^{-1}$ & 100 \\
FACET & 101 & 119 & $1.5<\theta<4.17$ & $3\,\mathrm{ab}^{-1}$ & 100 \\
\end{tabular}
\end{ruledtabular}
\caption{Detector inputs used for the displaced-photon projections.
The angles specify the HNL geometric acceptance, and $E_\gamma^{\rm thr}$
is the photon-energy requirement.}
\label{tab:detectors}
\end{table}
\subsection{Meson multiplicities and HNL production yields}\label{sec:multiplicity}
The inclusive number of HNLs produced at each experiment is the product of the parent-meson yield and the branching fraction ${\rm BR}(M\to N+X)$. Table~\ref{tab:multiplicities} lists the first ingredient: the multiplicity $f_M$ (the average number of mesons $M$ produced per collision) together with the event generator used to simulate it. At the beam dumps, a ``collision'' is one proton on target (POT), and for species simulated with Geant4 $f_M$ includes mesons produced anywhere in the target, whereas species simulated with Pythia8 Angantyr are generated in the first proton--nucleus collision only; their yields therefore omit secondary-hadron production in the target and are conservative. At the LHC, a collision corresponds to one inelastic $pp$ interaction, and only mesons in the forward hemisphere are counted. The total number of mesons is $f_M$ times the number of POT ($6\times10^{20}$ for SHiP and $10^{18}$ for NA62) or the number of inelastic collisions ($\simeq2.4\times10^{17}$ for $3\,\mathrm{ab}^{-1}$ at the LHC, taking $\sigma_{\rm inel}=79.5\,\mathrm{mb}$~\cite{TOTEM:2017asr}).
Our SHiP and NA62 multiplicities differ from the $400\,\mathrm{GeV}$ proton--proton values quoted in Ref.~\cite{Barducci:2024nvd} due to three effects.
\begin{table}[tbp]
\centering
\small
\begin{ruledtabular}
\begin{tabular}{lcclclcl}
   & & \multicolumn{2}{c}{SHiP ($400\,\mathrm{GeV}$ $p$+Mo)} & \multicolumn{2}{c}{NA62 ($400\,\mathrm{GeV}$ $p$+Cu/Fe)} &
  \multicolumn{2}{c}{FASER2 / FACET ($14\,\mathrm{TeV}$ $pp$)} \\
  \cmidrule(lr){3-4}\cmidrule(lr){5-6}\cmidrule(lr){7-8}
  Meson $M$ & Ref.~\cite{Barducci:2024nvd} & $f_M$ & Gen. & $f_M$ & Gen. & $f_M$ & Gen. \\
  \colrule
$\pi^0$    & 4.3                & 43.2                & G4             & 62.2               & G4              & 19.4                & EPOS \\
$\eta$     & 0.49               & 2.77                & G4             & 3.44               & G4              & 2.12                & EPOS \\
$\eta'$    & 0.055              & 0.105               & Ang.\ (ND)     & 0.102               & Ang.\ (ND)      & 0.228               & EPOS \\
$\rho^0$   & 0.58               & 1.42                & Ang.\ (ND)     & 1.05                & Ang.\ (ND)      & 2.34                & EPOS \\
$\omega$   & 0.57               & 1.43                & Ang.\ (ND)     & 1.08           & Ang.\ (ND)      & 2.19                & EPOS \\
$\phi$     & 0.021              & 0.050               & Ang.\ (ND)     & 0.038               & Ang.\ (ND)      & 0.263               & EPOS \\
$J/\psi$   & $4.7\times10^{-6}$ & $1.39\times10^{-5}$ & Ang.\ ($c\bar c$-onium) & $1.22\times10^{-5}$ & Ang.\ ($c\bar c$-onium) & $4.95\times10^{-4}$ & Py8 \\
$\Upsilon$ & $2.2\times10^{-9}$ & $8.2\times10^{-9}$  & Ang.\ ($b\bar b$-onium) & $7.3\times10^{-9}$  & Ang.\ ($b\bar b$-onium) & $6.67\times10^{-6}$ & Py8 \\
$D^+$      & $4.3\times10^{-4}\,^\dagger$ & $6.95\times10^{-5}$ & Ang.\ ($c\bar c$) & $6.13\times10^{-5}$ & Ang.\ ($c\bar c$) & $1.07\times10^{-2}$ & Py8 \\
$D^-$      & --                 & $7.85\times10^{-5}$ & Ang.\ ($c\bar c$) & $6.96\times10^{-5}$ & Ang.\ ($c\bar c$) & $1.09\times10^{-2}$ & Py8 \\
$D_s^+$    & $1.8\times10^{-4}\,^\dagger$ & $2.12\times10^{-5}$ & Ang.\ ($c\bar c$) & $1.87\times10^{-5}$ & Ang.\ ($c\bar c$) & $3.40\times10^{-3}$ & Py8 \\
$D_s^-$    & --                 & $2.36\times10^{-5}$ & Ang.\ ($c\bar c$) & $2.08\times10^{-5}$ & Ang.\ ($c\bar c$) & $3.41\times10^{-3}$ & Py8 \\
$B^+$      & $6\times10^{-8}\,^\dagger$   & $4.6\times10^{-8}$  & Ang.\ ($b\bar b$) & $4.08\times10^{-8}$ & Ang.\ ($b\bar b$) & $1.03\times10^{-3}$ & Py8 \\
$B^-$      & --                 & $4.0\times10^{-8}$  & Ang.\ ($b\bar b$) & $3.53\times10^{-8}$ & Ang.\ ($b\bar b$) & $1.03\times10^{-3}$ & Py8 \\
$\pi^+$    & --                 & 0.0175              & G4 (in target) & 0.146              & G4 (in target)  & 0.0663         & EPOS (in pipe) \\
$\pi^-$    & --                 & 0.0174              & G4 (in target) & 0.141              & G4 (in target)  & 0.0657         & EPOS (in pipe) \\
$K^+$      & --                 & $8.6\times10^{-3}$  & G4 (in target) & 0.049              & G4 (in target)  & 0.0354         & EPOS (in pipe) \\
$K^-$      & --                 & $4.8\times10^{-3}$  & G4 (in target) & 0.016              & G4 (in target)  & 0.0344         & EPOS (in pipe) \\
\end{tabular}
\end{ruledtabular}
\caption{Meson multiplicities $f_M$, the average number of mesons
produced per proton on target (SHiP, NA62) or per inelastic $pp$ collision
in the forward hemisphere (LHC). The second column gives the per-$pp$
values at $400\,\mathrm{GeV}$ from Ref.~\cite{Barducci:2024nvd}, where $^\dagger$ denotes charge-summed ($D^\pm$, $D_s^\pm$, $B^\pm$) multiplicities. ``Gen.'' is the
generator: G4 = Geant4~\cite{GEANT4:2002zbu,Allison:2006ve,Allison:2016lfl} (FTFP\_BERT) simulation of the full hadronic cascade
in the target, where for $\pi^\pm$ and $K^\pm$ only those decaying inside
the target are counted; Ang.\ = Pythia8 Angantyr~\cite{Bierlich:2022pfr,Bierlich:2018xfw}, with the simulated process
in brackets (ND = non-diffractive), first $p$+$A$ collision only; EPOS = EPOS-LHC~\cite{Pierog:2013ria} and Py8 = Pythia8~\cite{Bierlich:2022pfr}, both
from FORESEE~\cite{Kling:2021fwx}, where for $\pi^\pm$ and $K^\pm$ (``in pipe'') each bin is weighted by the in-flight decay probability before reaching the LHC beam pipe ($r=5\,\mathrm{cm}$) or TAS absorber ($20\,\mathrm{m}$).}
\label{tab:multiplicities}
\end{table}

\paragraph{Nuclear targets enhance production at the beam dumps.} SHiP and
NA62 collide protons with heavy nuclei (Mo at SHiP; Cu and Fe at NA62) rather than with single
protons. A proton hitting a nucleus can scatter on multiple nucleons, increasing meson multiplicities relative to a $pp$ collision. The
$\pi^0$ and $\eta$ multiplicities are larger still, by factors of about 10--14 and 6--7, because secondary hadrons produced in the target interact again
and generate additional mesons. Open charm is the main exception: summing $D^+$ with $D^-$ and $D_s^+$ with $D_s^-$ to match the charge-summed $pp$ values of Ref.~\cite{Barducci:2024nvd}, our Pythia8 Angantyr predictions lie below the $pp$ reference by factors of about 2.9--3.3 for $D^\pm$ and 4.0--4.6 for $D_s^\pm$, whereas the charge-summed $B^\pm$ yield lies above the $pp$ reference by a factor of about 1.3--1.4. These differences likely reflect the absence of NLO $K$-factors and secondary-cascade heavy-flavor production in our first-collision Pythia8 setup; we use these predictions without rescaling.

\paragraph{SHiP and NA62 are similar.} Both use the same $400\,\mathrm{GeV}$ SPS
beam, so their multiplicities differ by less than 26\% for most species, with the differences driven by the targets. Copper is lighter than molybdenum,
lowering the charm, beauty, and quarkonium yields per POT by about 11--12\%.
Conversely, the NA62 dump is much thicker than the $60\,\mathrm{cm}$ molybdenum target we simulate for SHiP
(19.6 against about 4 nuclear interaction lengths), so more secondary
interactions occur and the $\pi^0$ and $\eta$ yields are higher by 24--44\%. For $\pi^\pm$ and $K^\pm$, where Table~\ref{tab:multiplicities} counts only decays inside the target, the NA62 yields are larger by factors of 3.3--8.3, which likely reflects both the greater physical length of the dump ($3.2\,\mathrm{m}$ against $0.6\,\mathrm{m}$) and the deeper secondary cascade populating softer charged mesons with shorter lab decay lengths.

\begin{figure}[tbp]
\centering
\includegraphics[width=\linewidth]{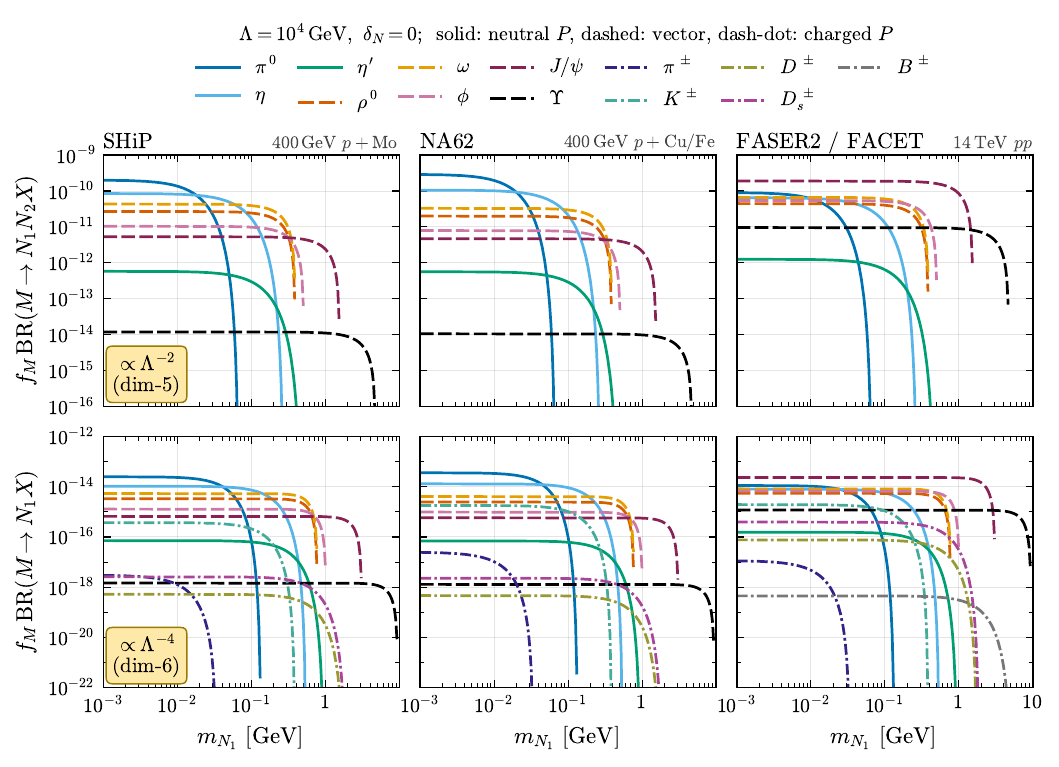}
\caption{Production of $N_1$ per collision by meson species, $f_M\times{\rm BR}(M\to N_1X)$, as a function of $m_{N_1}$ for $\Lambda=10^4\,\mathrm{GeV}$ and $\delta_N=0$. Here $f_M$ is the meson multiplicity of Table~\ref{tab:multiplicities} (per proton on target for SHiP and NA62, per inelastic $pp$ collision for the LHC), so the curves give the number of $N_1$ produced per collision before any acceptance or decay requirement. Columns: SHiP ($400\,\mathrm{GeV}$ $p$+Mo), NA62 ($400\,\mathrm{GeV}$ $p$+Cu/Fe), and the LHC at $\sqrt{s}=14\,\mathrm{TeV}$, shared by FASER2 and FACET. Top row: sterile--sterile pair production, $P^0\to\gamma N_1N_2$ and $V^0\to N_1N_2$, with $m_{N_2}=m_{N_1}$ and real $\alpha_{NB}^{21}$; these rates scale as $\Lambda^{-2}$ and end at $m_{N_1}=m_M/2$, and charged pseudoscalars have no such channel. Bottom row: active--sterile single production, $P^0\to\gamma\nu N_1$ and $V^0\to\nu N_1$ (each summed over $\nu$ and $\bar\nu$), and $P^\pm\to\ell^\pm\gamma N_1$ (for the single lepton flavor $\ell=\mu$ to which the HNLs couple); these rates scale as $\Lambda^{-4}$. The two rows have different vertical ranges. Colors identify the parent meson; solid lines: neutral pseudoscalars, dashed: vector mesons, dash-dotted: charged pseudoscalars. Each curve ends at the kinematic endpoint of its channel.}
\label{fig:fXBR}
\end{figure}

\paragraph{The LHC produces far more heavy mesons per collision.} While the
light-meson multiplicities are comparable (within a factor of a few) at the SPS and the LHC, heavy-meson production differs sharply: per collision, the LHC produces about 40
times more $J/\psi$, 150 times more $D^+$, 800 times more $\Upsilon$, and
$2\times10^4$ times more $B^+$. At the SPS, the collision energy per nucleon
pair, $\sqrt{s_{NN}}\simeq27\,\mathrm{GeV}$, kinematically suppresses charm and, especially, beauty production. SHiP,
however, records about 2500 times more collisions than the LHC. As a
result, SHiP produces about $5.6\times10^3$ times more $\pi^0$ ($2.6\times10^{22}$
against $4.6\times10^{18}$), while the LHC still produces about 9 times
more $B^+$ ($2.5\times10^{14}$ against $2.8\times10^{13}$). Light mesons therefore dominate the total HNL yield at the beam dumps (with $J/\psi$ and $\Upsilon$ taking over at SHiP above the light-meson thresholds), whereas heavy mesons supply a much larger share of the LHC yield.
Figure~\ref{fig:fXBR} shows the $N_1$ production yield from each meson decay channel as a function of $m_{N_1}$ for $\Lambda=10^4\,\mathrm{GeV}$ and degenerate HNLs ($\delta_N=0$). The yields are per collision and are evaluated before applying the exposure, geometric acceptance, and HNL decay requirements.
The top row shows $N_1N_2$ pair production through the dimension-five sterile--sterile dipole, and the bottom row shows single-HNL production through the dimension-six active--sterile dipole; the corresponding branching fractions scale as $\Lambda^{-2}$ and $\Lambda^{-4}$, respectively. At this benchmark, pair production gives the larger yield away from its kinematic endpoints; summed over species at $m_{N_1}=0.01\,\mathrm{GeV}$, it exceeds single production by a factor of about $6.4$--$7.4\times10^3$ across all three setups. At low HNL masses, the rates are approximately independent of $m_{N_1}$ and fall as each channel approaches its kinematic endpoint. For degenerate HNLs, pair production ends at $m_{N_1}=m_M/2$, whereas single-HNL production remains open up to $m_M$ for neutral parents and $m_M-m_\ell$ for charged pseudoscalars.

The SHiP and NA62 columns exhibit a similar progression with HNL mass. At the lowest masses, light neutral pseudoscalars dominate, with the $\eta$ pair-production channel exceeding the light-vector contributions in both columns, and $\pi^0$ providing more than half of the single production at the lowest masses. The long-lived charged pseudoscalars $\pi^\pm$ and $K^\pm$ contribute little at all four experiments because only those decaying before absorption---inside the target at SHiP and NA62, or before the beam pipe and TAS absorber at the LHC---are counted (Table~\ref{tab:multiplicities}). The larger $\pi^0$ and $\eta$ yields at NA62 reflect their higher simulated multiplicities per POT. As the lighter channels close, neutral vector mesons take over. At the LHC, the larger heavy-meson multiplicities enhance the contributions from $J/\psi$ and $\Upsilon$, whose pair-production channels extend the mass range to approximately $1.55$ and $4.73\,\mathrm{GeV}$, respectively. Charged charm and beauty mesons are also more prominent in the LHC sample, although they remain subleading where pair production is open. The common LHC production spectrum leads to different observable yields at FASER2 and FACET because their geometric acceptances, decay volumes, and photon selections differ.
\section{Displaced-photon signatures and event yields}
\label{sec:signals}
To compute the expected signal yields, we fold the inclusive HNL fluxes of Sec.~\ref{sec:experiments} with the decay probability inside the fiducial volume and the photon-energy selection. In the dipole scenario, the observable signal can arise either from the direct radiative decay $N_i\to\nu\gamma$ or from the transition $N_2\to N_1\gamma$, potentially followed by a second radiative decay. This cascade topology extends the sensitivity because the daughter HNL can produce a detectable photon even when the parent decays upstream of the fiducial volume. Below, we define our signal criterion and event-yield formalism for single- and pair-HNL production, derive the direct and cascade decay probabilities for producing at least one photon passing the fiducial and energy cuts, and illustrate with benchmark distributions how the HNL boost, lifetime, and energy threshold shape the observable signal.
\subsection{Signal-event definition}
\label{sec:event_def}
\begin{figure}[tbp]
    \centering
    \includegraphics[width=\linewidth]{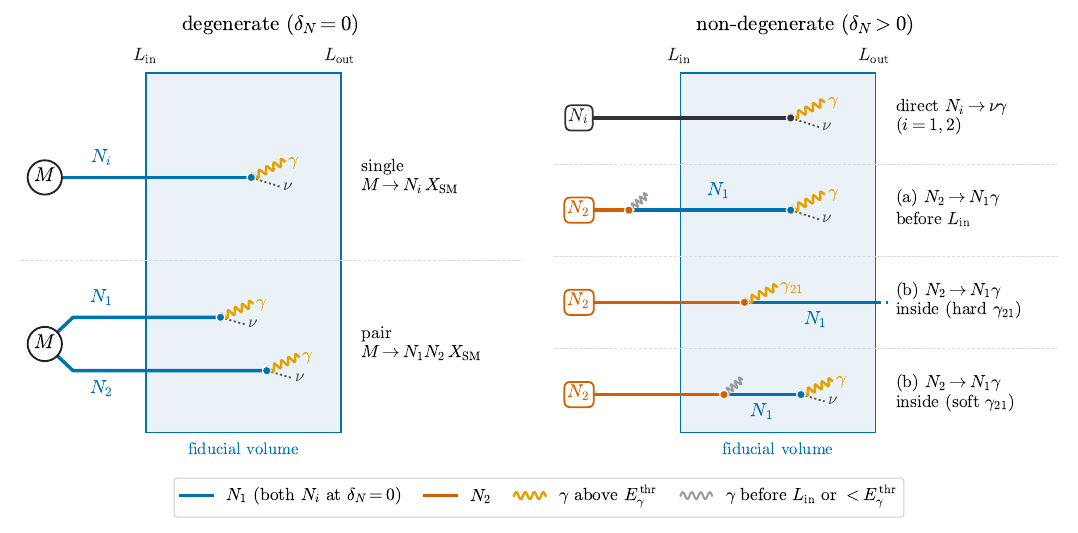}
    \caption{Schematic summary of the displaced-photon signal topologies of Sec.~\ref{sec:signals}. Left: degenerate benchmark ($\delta_N=0$), showing single production $M\to N_iX_{\rm SM}$ and pair production $M\to N_1N_2X_{\rm SM}$ (counted once whenever at least one HNL decays inside $[L_{\rm in},L_{\rm out}]$ with $E_\gamma\ge E_\gamma^{\rm thr}$, Eq.~\eqref{eq:Nevents}). Right: non-degenerate benchmark ($\delta_N>0$), where produced $N_1$ still decays directly via $N_1\to\nu\gamma$ while $N_2$ decays either directly via $N_2\to\nu\gamma$ or through the $N_2\to N_1\gamma$ cascades of Eqs.~\eqref{eq:Pbefore}--\eqref{eq:Pinside}: (a) transition before $L_{\rm in}$ with $N_1\to\nu\gamma$ inside, and (b) transition inside $[L_{\rm in},L_{\rm out}]$ with either a hard $\gamma_{21}$ above threshold or a soft $\gamma_{21}$ followed by $N_1\to\nu\gamma$ inside.}
    \label{fig:topologies}
\end{figure}

We count one signal event per meson decay in which at least one HNL decays inside the fiducial volume and emits a photon above the energy threshold. Several photons from the same meson decay therefore count as a single event. This is the quantity to which the zero-background condition $N_{\rm events}=3$ (95\% CL) applies: photons from the same decay chain are not independent Poisson counts, so the photon multiplicity cannot be used instead. We denote the single-HNL channels by $M\to N_i X_{\rm SM}$, where $X_{\rm SM}$ contains the accompanying SM particles ($\nu$, $\gamma\nu$, or $\ell^\pm\gamma$), and the pair channels by $M\to N_1N_2 X_{\rm SM}$ (with $X_{\rm SM}$ empty or a photon). The resulting displaced-photon topologies for both degenerate and non-degenerate HNLs are summarized schematically in Fig.~\ref{fig:topologies}. The expected number of events is
\begin{equation}
N_{\rm events}
=\sum_M N_M\left[\,\sum_{i=1,2}{\rm BR}(M\to N_i X_{\rm SM})
\left\langle P_{N_i}\right\rangle
+{\rm BR}(M\to N_1N_2 X_{\rm SM})
\left\langle 1-\left(1-P_{N_1}\right)\left(1-P_{N_2}\right)\right\rangle\right],
\label{eq:Nevents}
\end{equation}
where $P_{N_i}$ is the probability that a given $N_i$ produces at
least one photon above threshold from a decay inside the fiducial
volume. The first term counts single-HNL production, and the second counts pair production: a pair yields no event only if neither HNL produces an accepted photon, which occurs with probability $(1-P_{N_1})(1-P_{N_2})$. Because the two HNLs of a pair share the parent kinematics but decay independently, we evaluate this product for each sampled pair with each HNL carrying its own acceptance factor before taking the average.
$N_M$ denotes the total number of mesons of species
$M$ produced in the experiment, $N_M=f_M\,N_{\rm coll}$, with $f_M$
the multiplicities of Table~\ref{tab:multiplicities} and $N_{\rm coll}$ the number of POT at the beam dumps or of inelastic $pp$ collisions, $\sigma_{\rm inel}\mathcal{L}$, at the LHC. The brackets denote an
average over the meson spectrum and the decay kinematics,
including the geometric acceptance. In practice,
the HNLs from the decays $M\to N_i X_{\rm SM}$ are represented by
a set of samples $k$ with polar angle $\theta_k$,
momentum $p_k$, and weight $w_k$, normalized such that
$\sum_k w_k=N_M\,{\rm BR}(M\to N_i X_{\rm SM})$, and
\begin{equation}
N_M\,{\rm BR}(M\to N_i X_{\rm SM})\left\langle P_{N_i}\right\rangle
=\sum_k w_k\,\Theta_{\rm acc}(\theta_k)\,P_{N_i}(p_k),
\label{eq:average}
\end{equation}
where $\Theta_{\rm acc}(\theta_k)=1$ if the HNL direction points into the
detector and zero otherwise (Table~\ref{tab:detectors}).

\subsection{Radiative-decay kinematics and direct-decay probability}
\label{sec:direct}

We first collect the kinematic ingredients common to all radiative channels and then construct the probability
for a direct decay $N_i\to\nu\gamma$ to yield an accepted photon. The cascade $N_2\to N_1\gamma$ is built from the
same ingredients in Sec.~\ref{subsec:cascade}.

\paragraph{Two-body kinematics.}
Consider a generic radiative decay $N_i\to f\gamma$, where $f$ is either a light neutrino, $f=\nu$ with $m_f\simeq0$,
or the lighter HNL, $f=N_1$ with $m_f=m_{N_1}$. In the rest frame of $N_i$, the photon and the daughter have the fixed
energies
\begin{equation}
E_\gamma^*=\frac{m_{N_i}^2-m_f^2}{2m_{N_i}},\qquad
E_f^*=\frac{m_{N_i}^2+m_f^2}{2m_{N_i}},
\label{eq:Estar}
\end{equation}
and equal and opposite momenta of magnitude $E_\gamma^*$. Let $\theta^*$ denote the angle between the photon momentum
in the $N_i$ rest frame and the direction of flight of $N_i$ in the laboratory, and let
$\gamma_{N_i}=E_{N_i}/m_{N_i}$ and $\beta_{N_i}=p_{N_i}/E_{N_i}$, with $E_{N_i}$ and $p_{N_i}$ the laboratory energy and
momentum of $N_i$. The laboratory energy of the photon is then
\begin{equation}
E_\gamma=\gamma_{N_i}E_\gamma^*\left(1+\beta_{N_i}\cos\theta^*\right)
=\frac{E_\gamma^*}{m_{N_i}}\left(E_{N_i}+p_{N_i}\cos\theta^*\right),
\label{eq:Egamma_general}
\end{equation}
so that the photon energy lies between the kinematic endpoints
\begin{equation}
E_\gamma^{\min,\max}=\gamma_{N_i}E_\gamma^*\left(1\mp\beta_{N_i}\right)
=\frac{E_\gamma^*}{m_{N_i}}\left(E_{N_i}\mp p_{N_i}\right).
\label{eq:Egamma_endpoints}
\end{equation}
The two channels considered in this work follow as special cases. For the transition $N_2\to N_1\gamma$,
expressed through the relative splitting $\delta_N$,
\begin{equation}
E_\gamma^*=m_{N_1}\frac{\delta_N(2+\delta_N)}{2(1+\delta_N)},\qquad
E_\gamma=m_{N_1}\frac{\delta_N(2+\delta_N)}{2(1+\delta_N)}
\left[\gamma_{N_2}+\sqrt{\gamma_{N_2}^2-1}\,\cos\theta^*\right],
\label{eq:EgammaN2}
\end{equation}
while for $N_i\to\nu\gamma$ one has $E_\gamma^*=m_{N_i}/2$ and
\begin{equation}
E_\gamma=\frac{1}{2}\left(E_{N_i}+p_{N_i}\cos\theta^*\right),\qquad
E_\gamma^{\min,\max}=\frac{E_{N_i}\mp p_{N_i}}{2}.
\label{eq:EgammaN1}
\end{equation}
In the quasi-degenerate limit $\delta_N\ll1$, Eq.~\eqref{eq:EgammaN2} gives $E_\gamma^*\simeq m_{N_1}\delta_N$, smaller than
the direct-decay value $m_{N_1}/2$ by a factor $2\delta_N$. The transition photon can therefore fail the energy requirement even when
$N_2\to N_1\gamma$ dominates the $N_2$ width, unless the boost of $N_2$ compensates; at the same time, the daughter
carries almost the full energy and momentum of its parent, $E_{N_1}\simeq E_{N_2}m_{N_1}/m_{N_2}$.

\paragraph{Photon-energy acceptance.}
In general, the rest-frame angular distribution of a polarized fermion decaying radiatively can be written as
\begin{equation}
\frac{1}{\Gamma}\frac{d\Gamma}{d\cos\theta^*}=\frac{1}{2}\left(1+\mathcal{A}\cos\theta^*\right),\qquad
|\mathcal{A}|\le1,
\label{eq:angdist}
\end{equation}
where $\mathcal{A}$ combines the polarization of $N_i$ along its direction of flight and the decay asymmetry. Since
$E_\gamma$ grows monotonically with $\cos\theta^*$, a photon passes the threshold $E_\gamma^{\rm thr}$ if and only if
$\cos\theta^*>c_0$, with
\begin{equation}
c_0=\min\left[1,\ \max\left(-1,\ \frac{1}{\beta_{N_i}}\left(\frac{E_\gamma^{\rm thr}}{\gamma_{N_i}E_\gamma^*}-1\right)\right)\right].
\end{equation}
Integrating Eq.~\eqref{eq:angdist} over $c_0<\cos\theta^*\le1$ gives the threshold efficiency
\begin{equation}
P_{N_i}^{E_\gamma}=\frac{1-c_0}{2}+\frac{\mathcal{A}}{4}\left(1-c_0^2\right).
\label{eq:PEgamma_general}
\end{equation}
For Majorana HNLs, the photon angular
distribution in both $N_i\to\nu\gamma$ and $N_2\to N_1\gamma$ is isotropic at leading order, $\mathcal{A}=0$, independently of the
HNL polarization, as a consequence of CPT invariance~\cite{Balantekin:2018ukw}. The laboratory photon spectrum is then flat between the endpoints of Eq.~\eqref{eq:Egamma_endpoints}, and
Eq.~\eqref{eq:PEgamma_general} reduces to
\begin{equation}
P_{N_i}^{E_\gamma}
=\min\left[1,\ \max\left(0,\ \frac{E_\gamma^{\max}-E_\gamma^{\rm thr}}{E_\gamma^{\max}-E_\gamma^{\min}}\right)\right]
=\min\left[1,\ \max\left(0,\ \frac{E_{N_i}+p_{N_i}-m_{N_i}E_\gamma^{\rm thr}/E_\gamma^*}{2p_{N_i}}\right)\right],
\label{eq:PEgamma}
\end{equation}
which for $N_i\to\nu\gamma$ becomes $\min[1,\max(0,(E_{N_i}+p_{N_i}-2E_\gamma^{\rm thr})/(2p_{N_i}))]$. For an HNL at
rest, $P_{N_i}^{E_\gamma}=\Theta(E_\gamma^*-E_\gamma^{\rm thr})$. The efficiency vanishes when even the photon emitted
along the HNL direction is below threshold, $E_\gamma^{\max}<E_\gamma^{\rm thr}$, that is, for momenta below
\begin{equation}
p_{N_i}^{\min}=\max\left[0,\ \frac{m_{N_i}}{2}\left(\frac{E_\gamma^{\rm thr}}{E_\gamma^*}-\frac{E_\gamma^*}{E_\gamma^{\rm thr}}\right)\right]
\ \xrightarrow{\ f=\nu\ }\
\max\left[0,\ E_\gamma^{\rm thr}-\frac{m_{N_i}^2}{4E_\gamma^{\rm thr}}\right].
\label{eq:pmin}
\end{equation}
Above $p_{N_i}^{\min}$ the photon must still be emitted sufficiently forward.

\paragraph{Propagation and decay inside the fiducial volume.}
The fiducial volume is defined by its longitudinal boundaries $L_{\rm in}$ and $L_{\rm out}$ along the beam axis
(Table~\ref{tab:detectors}). An $N_i$ produced at the origin with polar angle $\theta_{N_i}$ has the longitudinal decay
length
\begin{equation}
L_{N_i}=c\tau_{N_i}\,\beta_{N_i}\gamma_{N_i}\cos\theta_{N_i}
=c\tau_{N_i}\,\frac{p_{N_i}\cos\theta_{N_i}}{m_{N_i}},
\qquad
c\tau_{N_i}=\frac{\hbar c}{\Gamma_{N_i}},
\label{eq:Ldecay}
\end{equation}
with $\Gamma_{N_1}=\Gamma(N_1\to\nu\gamma)$ and
$\Gamma_{N_2}=\Gamma(N_2\to\nu\gamma)+\Gamma(N_2\to N_1\gamma)$ from Eqs.~\eqref{eq:N2toN1}
and~\eqref{eq:Ni}. For the accepted angles, $\theta_{N_i}<28\,\mathrm{mrad}$, $\cos\theta_{N_i}>0.9996$, and we set $\cos\theta_{N_i}=1$ throughout. The propagation of an HNL is governed by its total width, irrespective of the channel through
which it eventually decays. The probability density for an $N_i$ created at longitudinal position $x$ to decay at
$y\ge x$ is
\begin{equation}
p_{N_i}(x,y)=\frac{1}{L_{N_i}}\exp\left[-\frac{y-x}{L_{N_i}}\right],
\label{eq:pdensity}
\end{equation}
so that the probability for an $N_i$ produced at the origin, whose trajectory lies within the geometric
acceptance, to decay inside the fiducial volume is
\begin{equation}
P_{N_i}^{\rm decay}=\int_{L_{\rm in}}^{L_{\rm out}}dy\,p_{N_i}(0,y)
=e^{-L_{\rm in}/L_{N_i}}-e^{-L_{\rm out}/L_{N_i}}.
\label{eq:PNi_decay}
\end{equation}

\paragraph{Direct-decay probability.}
Combining these ingredients and treating the photon-energy selection as factorized from the geometric
acceptance of the parent HNL, we obtain the probability that $N_i$ undergoes a direct decay
$N_i\to\nu\gamma$ inside the fiducial volume with a photon above threshold:
\begin{equation}
P_{N_i}^{\rm dir}={\rm BR}(N_i\to\nu\gamma)\,P_{N_i}^{\rm decay}\,P_{N_i}^{E_\gamma}
={\rm BR}(N_i\to\nu\gamma)\left[e^{-L_{\rm in}/L_{N_i}}-e^{-L_{\rm out}/L_{N_i}}\right]P_{N_i}^{E_\gamma},
\label{eq:PNi}
\end{equation}
with $P_{N_i}^{E_\gamma}$ from Eq.~\eqref{eq:PEgamma} evaluated with $E_\gamma^*=m_{N_i}/2$. Since $N_1$ decays only
through $N_1\to\nu\gamma$, the probability entering Eq.~\eqref{eq:Nevents} is $P_{N_1}=P_{N_1}^{\rm dir}$. The same
holds for $N_2$ when $\delta_N=0$, whereas for $\delta_N>0$ Eq.~\eqref{eq:PNi} gives only the direct contribution to
$P_{N_2}$, which is completed by the cascade terms of Sec.~\ref{subsec:cascade}.

Equation~\eqref{eq:PNi} makes the competing roles of the boost explicit. A larger momentum raises the photon-energy
acceptance, but it also lengthens $L_{N_i}$. For long-lived HNLs, $L_{N_i}\gg L_{\rm out}$, this reduces the decay
probability as $P_{N_i}^{\rm decay}\simeq(L_{\rm out}-L_{\rm in})/L_{N_i}\propto m_{N_i}/(c\tau_{N_i}p_{N_i})$, whereas for
short-lived HNLs, $L_{N_i}\ll L_{\rm in}$, it exponentially enhances the survival to the detector entrance. Which effect
prevails depends on $m_{N_i}$, $\Lambda$, and the detector configuration, as quantified in Sec.~\ref{sec:kinematics}.
\subsection{Cascade decays and the degenerate limit}
\label{subsec:cascade}
For $m_{N_2}>m_{N_1}$ the heavier state can also decay through the transition $N_2\to N_1\gamma$, with
${\rm BR}(N_2\to N_1\gamma)=R_\gamma/(1+R_\gamma)$ as given in Sec.~\ref{sec:framework}, while $N_1$ still decays only
through $N_1\to\nu\gamma$. The event count is again given by Eq.~\eqref{eq:Nevents} with $P_{N_1}=P_{N_1}^{\rm dir}$ from
Eq.~\eqref{eq:PNi}; only $P_{N_2}$ is modified. Its new ingredient is the cascade $N_2\to N_1\gamma$,
$N_1\to\nu\gamma$, which involves two decay vertices that may lie in different regions along the trajectory and
two photons that may or may not pass the threshold.

\paragraph{Cascade kinematics.}
At fixed $N_2$ momentum, a single variable, the photon emission angle $\theta^*$ in the $N_2$ rest frame, fixes the
complete final state of the transition. By Eq.~\eqref{eq:Egamma_general} with $f=N_1$, the transition photon and the
daughter carry the laboratory energies
\begin{equation}
E_\gamma(\theta^*)=\gamma_{N_2}E_\gamma^*\left(1+\beta_{N_2}\cos\theta^*\right),\qquad
E_{N_1}(\theta^*)=\gamma_{N_2}\left(E_{N_1}^*-\beta_{N_2}E_\gamma^*\cos\theta^*\right),
\label{eq:cascade_kin}
\end{equation}
with $E_\gamma^*$ and $E_{N_1}^*$ from Eq.~\eqref{eq:Estar}. The two energies are anticorrelated: a transition photon
emitted backwards, and hence likely to fail the threshold, leaves a harder daughter, whose own photon is more likely to
pass it, and whose decay length is longer. We therefore retain the full $\theta^*$ dependence rather than averaging the
two decays independently. The quantities that depend on $\theta^*$ are
\begin{equation}
\Theta_\gamma(\theta^*)\equiv\Theta\big(E_\gamma(\theta^*)-E_\gamma^{\rm thr}\big),\qquad
L_{N_1}(\theta^*),\qquad
P_{N_1}^{E_\gamma}(\theta^*),
\end{equation}
where $L_{N_1}$ and $P_{N_1}^{E_\gamma}$ are given by Eqs.~\eqref{eq:Ldecay} and~\eqref{eq:PEgamma} evaluated with the
daughter momentum $p_{N_1}=(E_{N_1}^2-m_{N_1}^2)^{1/2}$. The daughter is deflected from the $N_2$ direction by an angle
of at most $E_\gamma^*/p_{N_1}$, since its transverse momentum cannot exceed $E_\gamma^*$. This deflection is negligible compared with the angular acceptances of SHiP and NA62, and at small $\delta_N$. For $m_{N_1}\gtrsim0.5\,\mathrm{GeV}$ and $\delta_N\sim1$, however, it can reach a few mrad, comparable to the narrow acceptances of FASER2 ($1.56\,\mathrm{mrad}$) and FACET ($2.67\,\mathrm{mrad}$ width); neglecting it is a simplifying approximation on the prompt-transition lower edge at the LHC detectors, while the high-$\Lambda$ region (dominated by $N_2\to N_1\gamma$ inside the fiducial volume) is unaffected.

\paragraph{Decay topologies.}
Let $x$ and $y\geq x$ be the longitudinal positions of the $N_2$ and $N_1$ decays, distributed according to
$p_{N_2}(0,x)$ and $p_{N_1}(x,y)$ of Eq.~\eqref{eq:pdensity}. For a given $\theta^*$ the cascade yields an accepted
photon in the following cases (right panel of Fig.~\ref{fig:topologies}), which exhaust all possibilities, since an $N_2$ decaying beyond $L_{\rm out}$ yields
nothing:
\begin{itemize}
\item[(a)] $x<L_{\rm in}$: the transition photon is lost upstream, and the event is detected only if the daughter decays
inside the fiducial volume, $L_{\rm in}<y<L_{\rm out}$, with its photon above threshold;
\item[(b)] $L_{\rm in}<x<L_{\rm out}$: the event is detected unless both the transition photon fails the threshold and
the daughter fails to give an accepted photon from a decay at $y<L_{\rm out}$.
\end{itemize}
Since the transition photon energy is fixed by $\theta^*$ while the daughter photon is emitted isotropically in the
$N_1$ rest frame, independently of the transition, the two contributions read
\begin{align}
P_{\rm before}(\theta^*)&=P_{N_1}^{E_\gamma}(\theta^*)\,\mathcal{P}_{\rm before},
\quad
\mathcal{P}_{\rm before}\equiv\int_0^{L_{\rm in}}\!dx\,p_{N_2}(0,x)\int_{L_{\rm in}}^{L_{\rm out}}\!dy\,p_{N_1}(x,y),
\label{eq:Pbefore}\\
P_{\rm inside}(\theta^*)&=\Theta_\gamma\,P_{N_2}^{\rm decay}+\big(1-\Theta_\gamma\big)P_{N_1}^{E_\gamma}\, \mathcal{P}_{\rm inside},\quad
\mathcal{P}_{\rm inside}\equiv\int_{L_{\rm in}}^{L_{\rm out}}\!dx\,p_{N_2}(0,x)\int_x^{L_{\rm out}}\!dy\,p_{N_1}(x,y),
\label{eq:Pinside}
\end{align}
with $P_{N_2}^{\rm decay}$ from Eq.~\eqref{eq:PNi_decay}. The ``at least one photon'' structure of
Eq.~\eqref{eq:Pinside} ensures that a cascade with both decays inside the volume is counted once, whether one or both
photons pass the threshold, in accordance with the event definition of Sec.~\ref{sec:event_def}. The purely
geometric factors $\mathcal{P}_{\rm before}$ and $\mathcal{P}_{\rm inside}$ depend only on $L_{\rm in}$, $L_{\rm out}$,
$L_{N_2}$, and $L_{N_1}(\theta^*)$. Since the decay densities are exponential, the longitudinal integrals can be
carried out analytically; the resulting closed forms are given in Eqs.~\eqref{eq:Pbefore_closed}--\eqref{eq:Pinside_closed}
of Appendix~\ref{app:cascade}.

\paragraph{Total $N_2$ probability.}
Adding the direct decay of Eq.~\eqref{eq:PNi}, the probability that an accepted $N_2$ yields at least one photon above
threshold from a decay inside the fiducial volume is
\begin{equation}
P_{N_2}=P_{N_2}^{\rm dir}
+{\rm BR}(N_2\to N_1\gamma)\,\frac{1}{2}\int_{-1}^{1}d\cos\theta^*
\left[P_{\rm before}(\theta^*)+P_{\rm inside}(\theta^*)\right],
\label{eq:PN2}
\end{equation}
where the angular average uses the isotropic distribution of Eq.~\eqref{eq:angdist} with $\mathcal{A}=0$.
Since $P_{N_2}^{\rm decay}$ does not depend on $\theta^*$, the first term of Eq.~\eqref{eq:Pinside} averages to
$P_{N_2}^{\rm decay}\,P_{N_2\to N_1\gamma}^{E_\gamma}$, where $P_{N_2\to N_1\gamma}^{E_\gamma}$ is the threshold
efficiency of Eq.~\eqref{eq:PEgamma} for the transition photon. The remaining terms are evaluated for each
$N_2$ sample with the closed forms of Appendix~\ref{app:cascade}, leaving only the $\cos\theta^*$ integral to be
evaluated numerically. For the pair channels, the probabilities $P_{N_1}$ and $P_{N_2}$ are combined as in
Eq.~\eqref{eq:Nevents}.

\paragraph{Limiting cases.}
Equation~\eqref{eq:PN2} interpolates between three simple regimes, which explain the features of the
non-degenerate sensitivities in Sec.~\ref{sec:reach_split}.
\begin{itemize}
\item[(i)] \emph{Degenerate limit}, $\delta_N\to0$. Both ${\rm BR}(N_2\to N_1\gamma)\propto\delta_N^3$ and
$E_\gamma^*\propto\delta_N$ vanish, so the cascade term disappears continuously and $P_{N_2}\to P_{N_2}^{\rm dir}$ with
${\rm BR}(N_2\to\nu\gamma)=1$. Both HNLs are then described by Eq.~\eqref{eq:PNi}, as in the degenerate benchmark,
while the pair-production term of Eq.~\eqref{eq:Nevents} still contributes.
\item[(ii)] \emph{Prompt transition}, $L_{N_2}\ll L_{\rm in},L_{N_1}$. Then
$\mathcal{P}_{\rm before}\to e^{-L_{\rm in}/L_{N_1}}-e^{-L_{\rm out}/L_{N_1}}$ and
$\mathcal{P}_{\rm inside},P_{N_2}^{\rm decay}\to0$, so that
$P_{N_2}\simeq{\rm BR}(N_2\to N_1\gamma)\,\langle P_{N_1}^{\rm dir}\rangle_{\theta^*}$. The $N_2$ effectively acts as an
additional source of $N_1$ at the production point, with the daughter spectrum of Eq.~\eqref{eq:cascade_kin}.
\item[(iii)] \emph{Long-lived $N_2$}, $L_{N_2}\gg L_{\rm out}$. All contributions involving an $N_2$ decay at
$x<L_{\rm out}$ become proportional to $1/L_{N_2}$. Since
${\rm BR}(N_2\to N_1\gamma)/L_{N_2}=\Gamma(N_2\to N_1\gamma)\,m_{N_2}/(\hbar c\,p_{N_2})$, the cascade contribution is
then set by the transition width alone, independently of $\Gamma(N_2\to\nu\gamma)$. It scales as $\Lambda^{-2}$ when the
daughter photon is not needed (transition inside the volume with $\Theta_\gamma=1$) and falls faster when the signal
relies on the subsequent decay of a long-lived $N_1$.
\end{itemize}

\subsection{Benchmark decay probabilities and photon spectra}
\label{sec:kinematics}
Sections~\ref{sec:direct} and~\ref{subsec:cascade} express the signal probability of each HNL in terms of
its momentum, its laboratory decay length relative to the detector position, and the emitted photon energy
relative to the threshold. Before turning to the sensitivities, we evaluate these quantities at each experiment to see
which of the regimes identified above are realized in practice. We fix $\Lambda=10^4\,\mathrm{GeV}$ and consider three
benchmark masses, $m_{N_1}=0.01$, $0.1$, and $1\,\mathrm{GeV}$, corresponding to long-lived, intermediate, and
short-lived $N_1$, respectively. We follow the signal chain in three steps: the momentum spectrum of the HNLs
inside the geometric acceptance, the probability that they decay inside the fiducial volume with a photon above
threshold, and the resulting photon spectra. The angle--momentum distributions of the parent mesons and of the
produced $N_1$, together with the corresponding acceptance fractions and parent-meson momentum breakdown, are given in Appendix~\ref{app:spectra}.

\begin{figure}[tbp]
    \centering
    \includegraphics[width=\linewidth]{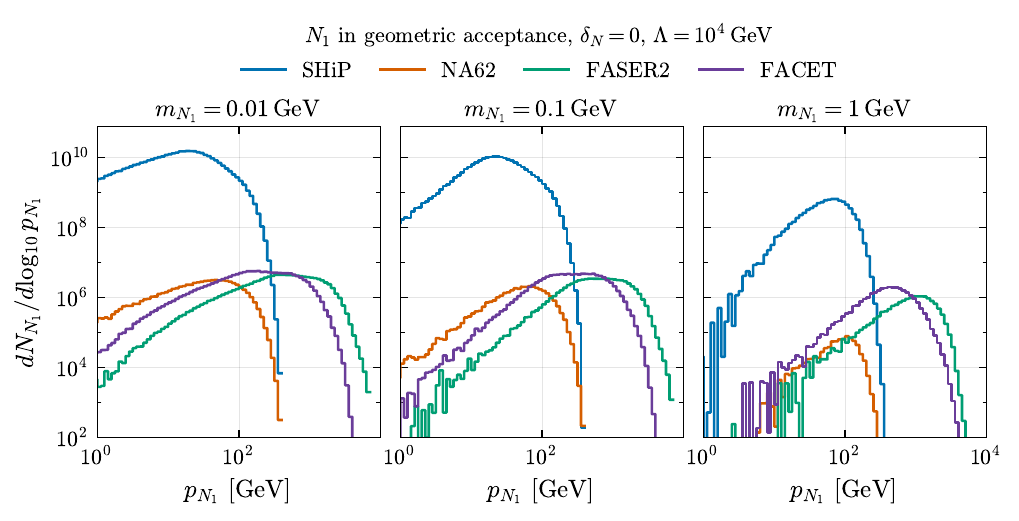}
    \caption{Momentum spectrum $dN/d\log_{10}p$ of $N_1$ inside the geometric acceptance of each detector, for $m_{N_1}=0.01$, $0.1$, and $1\,\mathrm{GeV}$ at $\Lambda=10^4\,\mathrm{GeV}$ and $\delta_N=0$, summed over all production channels.}
    \label{fig:kin_n1_mom}
\end{figure}

\paragraph{Accepted HNL flux.}
Figure~\ref{fig:kin_n1_mom} shows the momentum spectra of $N_1$ within the geometric acceptance of each detector,
summed over all production channels and retaining the absolute normalization,
\begin{equation}
\frac{dN_{N_1}^{\rm acc}}{d\log_{10}p}=\frac{1}{\Delta\log_{10}p}\sum_{\theta}\,\sum_{p\in{\rm bin}}N_{N_1}(\theta,p)\,\Theta_{\rm acc}(\theta),
\label{eq:dNacc}
\end{equation}
where $N_{N_1}(\theta,p)$ is the lab-frame distribution of produced $N_1$ (Eq.~\eqref{eq:NN1}). For the pair channels
$M\to N_1N_2 X_{\rm SM}$, every accepted $N_1$ is counted, whether or not its partner is accepted. These spectra do not yet
include the decay probability.

SHiP provides the largest accepted flux at all three masses, owing to its large exposure and broad angular coverage.
At small masses, its spectrum has a large low-momentum component; increasing $m_{N_1}$ shifts the spectrum to
higher momenta and reduces the yield by roughly two orders of magnitude between $0.01$ and $1\,\mathrm{GeV}$. NA62 follows the same trend with a lower normalization, reflecting its
smaller exposure and narrower acceptance. The FASER2 and FACET spectra are harder and extend to several TeV. Although both detectors see the
same LHC production spectrum, their acceptances select different parts of it: FACET receives a larger contribution at
intermediate momenta, whereas FASER2 selects the most energetic HNLs emitted closest to the beam axis.

The minimum $N_1$ momentum $p_{N_1}^{\min}$ of Eq.~\eqref{eq:pmin}, below which even a photon emitted along the
$N_1$ direction fails the threshold, lies at or below $1\,\mathrm{GeV}$ for SHiP and NA62 and removes only a few percent of the accepted $N_1$. By contrast, the $100\,\mathrm{GeV}$ threshold of FASER2 and FACET ($p_{N_1}^{\min}\simeq100\,\mathrm{GeV}$) cuts out a sizable low-momentum tail at small masses: at
$m_{N_1}=0.01\,\mathrm{GeV}$, $14\%$ (FASER2) and $33\%$ (FACET) of the accepted $N_1$ lie below $p_{N_1}^{\min}$.

\begin{figure}[tbp]
    \centering
    \includegraphics[width=\linewidth]{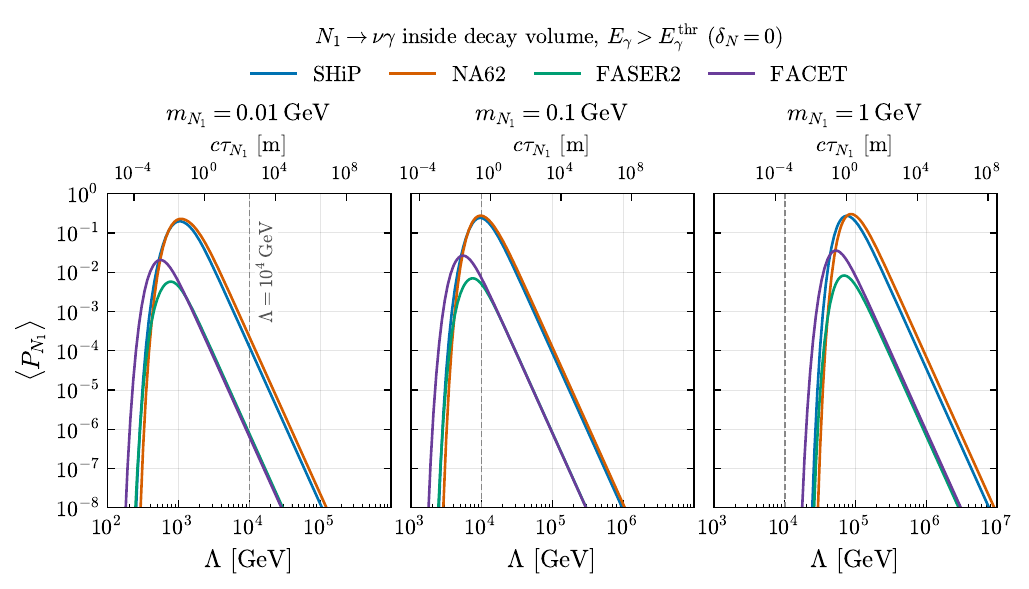}
    \caption{Probability that an accepted $N_1$ decays via $N_1\to\nu\gamma$ inside the decay volume with
    the photon above threshold, $\langle P_{N_1}\rangle$ of Eq.~\eqref{eq:Pdecay}, averaged over the $N_1$ spectrum in acceptance ($\delta_N=0$, all production channels), as a function
    of $\Lambda$, for $m_{N_1}=0.01$, $0.1$, and $1\,\mathrm{GeV}$. The top axis gives the corresponding rest-frame $c\tau_{N_1}\propto\Lambda^4$. The dashed
    line marks the benchmark $\Lambda=10^4\,\mathrm{GeV}$. To the left of each peak most $N_1$ decay before the detector; to the right most decay beyond it, and $\langle P_{N_1}\rangle\propto\Lambda^{-4}$.}
    \label{fig:kin_decay_prob}
\end{figure}

\paragraph{Decay probability.} The probability that an $N_1$ decays inside
the detector depends on its lab-frame decay length compared with the
distance to the detector. The proper decay length scales as
$c\tau_{N_1}\propto\Lambda^4/m_{N_1}^3$, giving
$c\tau_{N_1}\simeq330\,\mathrm{m}$, $0.33\,\mathrm{m}$, and $3.3\times10^{-4}\,\mathrm{m}$ for the
three benchmark masses at $\Lambda=10^4\,\mathrm{GeV}$. Figure~\ref{fig:kin_decay_prob}
shows the probability $P_{N_1}$ of Eq.~\eqref{eq:PNi}, averaged over the $N_1$ in acceptance, as a
function of $\Lambda$:
\begin{equation}
\langle P_{N_1}\rangle=
\frac{\sum_k w_k(\Lambda)\,\Theta_{\rm acc}(\theta_k)
\left[e^{-L_{\rm in}/L_{N_1,k}}-e^{-L_{\rm out}/L_{N_1,k}}\right]P_{N_1,k}^{E_\gamma}}
{\sum_k w_k(\Lambda)\,\Theta_{\rm acc}(\theta_k)},
\qquad
L_{N_1,k}=c\tau_{N_1}\frac{p_k}{m_{N_1}},
\label{eq:Pdecay}
\end{equation}
where the sums run over the $N_1$ samples of all production channels,
$P^{E_\gamma}_{N_1,k}$ is the threshold efficiency of Eq.~\eqref{eq:PEgamma}, and
${\rm BR}(N_1\to\nu\gamma)=1$. The denominator counts all accepted $N_1$, so
$\langle P_{N_1}\rangle$ is the fraction of accepted $N_1$ that decay in
the fiducial volume with a photon above threshold. The weights
$w_k(\Lambda)$ contain the $\Lambda^{-4}$ ($M\to N_1X_{\rm SM}$) and $\Lambda^{-2}$ ($M\to N_1N_2 X_{\rm SM}$) production
factors; they do not cancel in the ratio because the two classes have different momentum spectra, but at
$\Lambda\gtrsim10^3\,\mathrm{GeV}$ the pair channels dominate and the average is governed by their spectrum. The
number of $N_1\to\nu\gamma$ decays with a photon above threshold is
$N_{N_1}^{\rm acc}\langle P_{N_1}\rangle$, where
$N_{N_1}^{\rm acc}$ is obtained by integrating Eq.~\eqref{eq:dNacc}; the event count of Eq.~\eqref{eq:Nevents} further combines the two HNLs of a pair.

Each curve in Fig.~\ref{fig:kin_decay_prob} peaks where the lab-frame decay
length matches the distance to the detector. At smaller
$\Lambda$, $N_1$ decays before reaching the detector and the
probability is exponentially suppressed. At larger $\Lambda$, most $N_1$
decay beyond the detector ($L_{N_1}\gg L_{\rm out}$), and
$\langle P_{N_1}\rangle\simeq\langle (L_{\rm out}-L_{\rm in})P^{E_\gamma}_{N_1}/L_{N_1}\rangle\propto\Lambda^{-4}$. For a single
momentum, the maximum of $e^{-L_{\rm in}/L}-e^{-L_{\rm out}/L}$ is
$r^{-1/(r-1)}(1-1/r)$ with $r=L_{\rm out}/L_{\rm in}$. Consequently, SHiP and NA62, whose decay volumes are long relative to their baselines ($r\simeq2.5$--$2.8$), reach peak probabilities of $0.2$--$0.3$, whereas FACET ($r\simeq1.18$) and FASER2 ($r\simeq1.03$) peak at a few percent and below $1\%$, respectively. The peak height increases with $m_{N_1}$ because heavier HNLs are harder and lose fewer photons to $E_\gamma^{\rm thr}$, most visibly at FASER2 and FACET, while the peak position shifts to larger $\Lambda$. At $\Lambda=10^4\,\mathrm{GeV}$ (dashed line),
$m_{N_1}=0.1\,\mathrm{GeV}$ lies close to the maximum, $m_{N_1}=0.01\,\mathrm{GeV}$ is in
the long-lifetime regime, and $m_{N_1}=1\,\mathrm{GeV}$ is so short-lived that
virtually no $N_1$ reach any of the detectors.

\begin{figure}[tbp]
    \centering
\includegraphics[width=\linewidth]{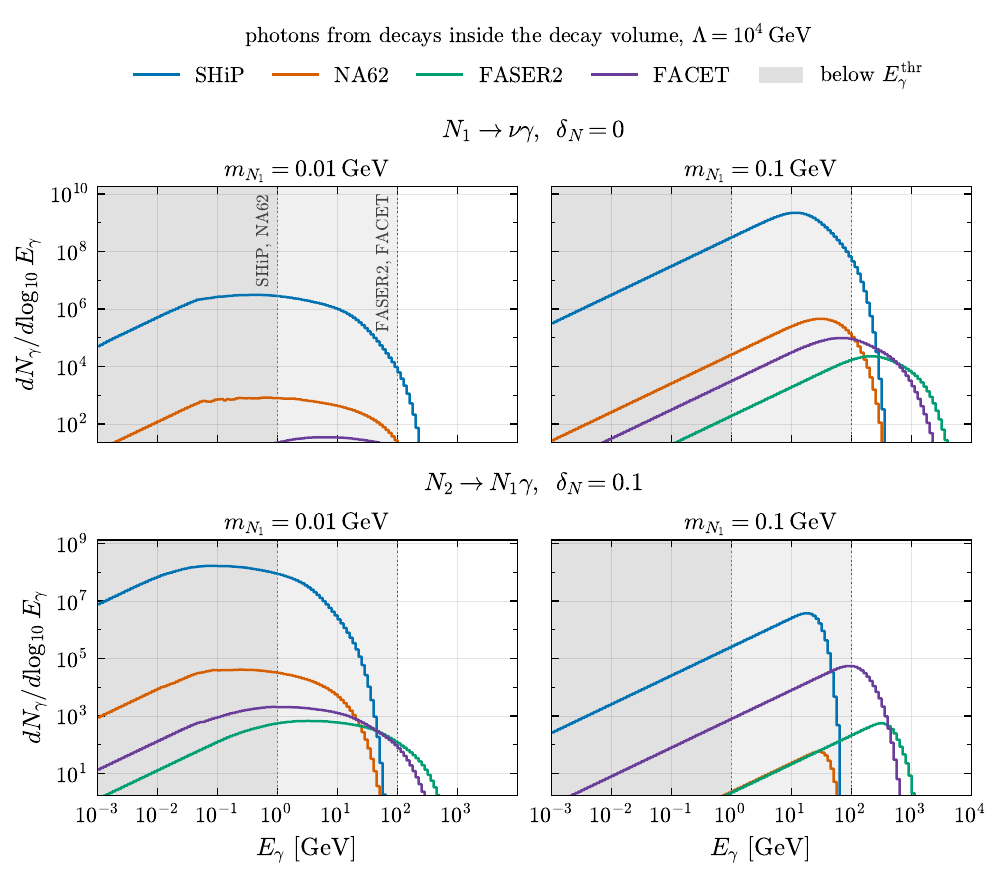}
    \caption{Lab-frame energy spectra of photons from decays inside the decay volume at $\Lambda=10^4\,\mathrm{GeV}$, for
    $m_{N_1}=0.01$ and $0.1\,\mathrm{GeV}$. Top row: $N_1\to\nu\gamma$ ($\delta_N=0$). Bottom row: $N_2\to N_1\gamma$ with
    $m_{N_2}=(1+\delta_N)m_{N_1}$ and $\delta_N=0.1$, for accepted $N_2$ from all production channels ($M\to N_2 X_{\rm SM}$ and $M\to N_1N_2 X_{\rm SM}$),
    weighted by $\mathrm{BR}(N_2\to N_1\gamma)$. Photon emission is taken to be isotropic in the rest frame, so
    $E_\gamma$ is flat between $\gamma E_\gamma^*(1\mp\beta)$, with $E_\gamma^*=m_{N_1}/2$ ($\delta_N=0$) or
    $(m_{N_2}^2-m_{N_1}^2)/(2m_{N_2})$ ($\delta_N=0.1$). Dotted lines and shaded bands mark the photon thresholds. The $m_{N_1}=1\,\mathrm{GeV}$ benchmark is omitted because all $N_1$ ($c\tau_{N_1}=3.3\times10^{-4}\,\mathrm{m}$) and $N_2$ ($c\tau_{N_2}=5.7\times10^{-6}\,\mathrm{m}$) decay before reaching the detectors.}
    \label{fig:kin_gamma_energy}
\end{figure}
Figure~\ref{fig:kin_gamma_energy} shows the laboratory-frame photon-energy spectra from HNL decays occurring inside the detector decay volumes at $\Lambda=10^4\,\mathrm{GeV}$ for $m_{N_1}=0.01$ and $0.1\,\mathrm{GeV}$. The upper row corresponds to $N_1\to\nu\gamma$ ($\delta_N=0$), and the lower row to $N_2\to N_1\gamma$ ($\delta_N=0.1$), weighted by $\mathrm{BR}(N_2\to N_1\gamma)$. In contrast to Fig.~\ref{fig:kin_n1_mom}, these distributions include the survival and in-volume decay probability:
\begin{equation}
\frac{dN_\gamma}{d\log_{10}E_\gamma}=\sum_k w_k\,{\rm BR}_k\left[e^{-L_{\rm in}/L_k}-e^{-L_{\rm out}/L_k}\right]
\frac{1}{2}\int_{-1}^{1}d\cos\theta^*\,
\delta\!\left(\log_{10}E_\gamma-\log_{10}\left[\gamma_k E_\gamma^*\left(1+\beta_k\cos\theta^*\right)\right]\right),
\end{equation}
where the sum runs over the accepted samples of the decaying HNL (with weight $w_k$, Lorentz factor $\gamma_k$, and velocity $\beta_k$), $\theta^*$ is the rest-frame emission angle, and $E_\gamma^*=m_{N_1}/2$ with ${\rm BR}_k=1$ for $N_1\to\nu\gamma$, or $E_\gamma^*=(m_{N_2}^2-m_{N_1}^2)/(2m_{N_2})$ with ${\rm BR}_k={\rm BR}(N_2\to N_1\gamma)$ for $N_2\to N_1\gamma$. No photon threshold is applied in these spectra; it is indicated by the dotted lines.

For $N_2\to N_1\gamma$, the rest-frame photon energy is set by the mass splitting, so at the same parent boost this transition produces softer photons than $N_i\to\nu\gamma$. Lifetime selection can reverse this ordering: for $m_{N_1}=0.1\,\mathrm{GeV}$, the $\delta_N=0.1$ spectra peak at comparable or higher energies than the $\delta_N=0$ spectra, even though $E_\gamma^*\simeq0.095\,m_{N_1}$ is about five times smaller than $m_{N_1}/2$. Because $N_2$ has a much shorter lifetime than $N_1$ ($c\tau_{N_2}=0.57\,\mathrm{cm}$ versus $c\tau_{N_1}=33\,\mathrm{cm}$), only the most energetic $N_2$ survive to the detector. For $m_{N_1}=0.01\,\mathrm{GeV}$, by contrast, most transition photons fall below threshold: $89\%$ at SHiP, $77\%$ at NA62, and over $98\%$ at FASER2 and FACET.

For the two lighter mass benchmarks, SHiP provides the largest total photon yield in all four panels, while FASER2 and FACET dominate at the highest photon energies ($E_\gamma\gtrsim200\,\mathrm{GeV}$). FASER2 and FACET receive harder spectra because they select highly boosted HNLs produced at the LHC, and at $m_{N_1}=0.1\,\mathrm{GeV}$ FACET yields more transition photons than NA62.

At $m_{N_1}=1\,\mathrm{GeV}$ (omitted from Fig.~\ref{fig:kin_gamma_energy}), both $N_1$ and $N_2$ decay before reaching the detectors: their proper decay lengths ($c\tau_{N_1}=3.3\times10^{-4}\,\mathrm{m}$ and $c\tau_{N_2}=5.7\times10^{-6}\,\mathrm{m}$) are too short for an appreciable flux to survive, even after accounting for the laboratory boost. This illustrates how a nonzero production yield can nevertheless give a negligible displaced-photon signal.
\section{Projected sensitivities}
\label{sec:results}
We present the projected sensitivities of SHiP, NA62, FASER2, and FACET in the plane of the lighter HNL mass and the new-physics scale, using a common three-event criterion. We first discuss the degenerate benchmark and explain what sets the boundaries of the sensitivity regions. We then examine how a nonzero mass splitting shifts the meson-production thresholds and changes the reach through the radiative transition of the heavier HNL.
\subsection{Sensitivity for degenerate HNLs}
\label{sec:reach_scenario1}
\begin{figure}[tbp]
    \centering
    \includegraphics[width=0.95\linewidth]{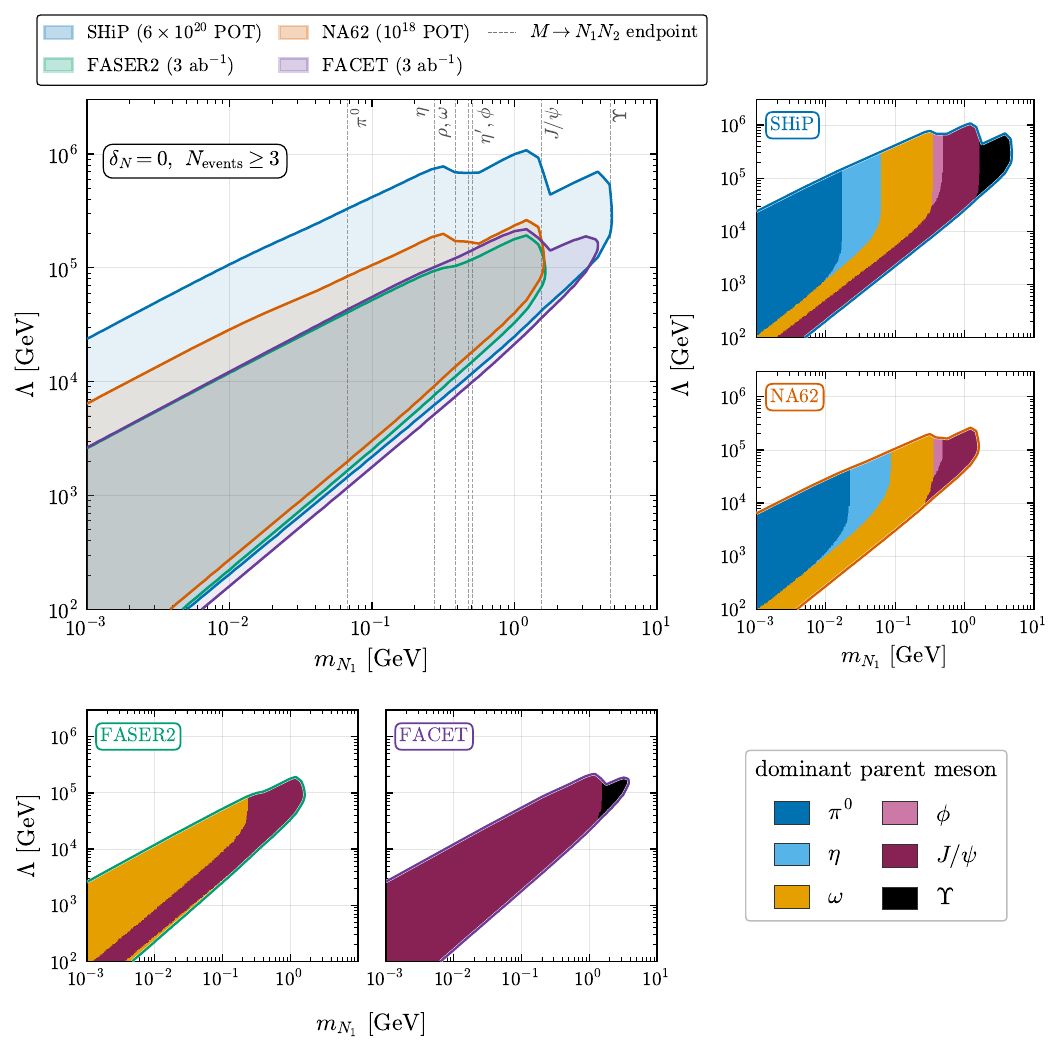}
    \caption{Top left: sensitivity of SHiP, NA62, FASER2, and FACET to degenerate HNLs ($\delta_N=0$) in the $(m_{N_1},\Lambda)$ plane, through $N_{1,2}\to\nu\gamma$ inside the decay volume, with all production channels $M\to N_i X_{\rm SM}$ and $M\to N_1N_2 X_{\rm SM}$ and the event definition of Eq.~\eqref{eq:Nevents}. The shaded regions contain at least three signal events, for $6\times10^{20}$ POT at SHiP, $10^{18}$ POT at NA62, and $3\,\mathrm{ab}^{-1}$ at the LHC; vertical dashed lines mark the $M\to N_1N_2 X_{\rm SM}$ kinematic endpoints. Right and bottom: dominant parent meson contributing to $N_{\rm events}$ inside each detector's sensitivity region, using the color palette of Fig.~\ref{fig:fXBR}.}
    \label{fig:reach_scenario1}
\end{figure}

Figure~\ref{fig:reach_scenario1} shows the region of the $(m_{N_1},\Lambda)$ plane in which each experiment expects at
least three signal events, Eq.~\eqref{eq:Nevents}, for $\delta_N=0$. In this limit, the transition $N_2\to N_1\gamma$ is
closed, both HNLs decay only through $N_i\to\nu\gamma$, and $P_{N_1}$ and $P_{N_2}$ are both given by
Eq.~\eqref{eq:PNi}. The signal is dominated by the sterile--sterile channels $M\to N_1N_2 X_{\rm SM}$: since the ratio of pair
to single production grows as $\Lambda^2$, these channels already supply $99.98\%$ of the events at $m_{N_1}=0.1\,\mathrm{GeV}$ and
$\Lambda=10^4\,\mathrm{GeV}$ at every experiment, and their share increases further at the larger values of $\Lambda$ where
the sensitivity boundaries lie.
Each region is bounded by two edges, corresponding to the two sides of the decay-probability maximum in
Fig.~\ref{fig:kin_decay_prob}.

\paragraph{Upper edge.} At large $\Lambda$, the HNLs are long-lived, $L_{N_i}\gg L_{\rm out}$, and
$P_{N_i}^{\rm decay}\simeq(L_{\rm out}-L_{\rm in})\,m_{N_i}/(c\tau_{N_i}\,p_{N_i})$. With $c\tau_{N_i}\propto\Lambda^4/m_{N_i}^3$
and a pair-production rate $\propto\Lambda^{-2}$, the number of events scales as
\begin{equation}
N_{\rm events}\propto N_M\,\frac{(L_{\rm out}-L_{\rm in})\,m_{N_1}^4}{\langle p_{N_1}\rangle\,\Lambda^6}
\quad\Longrightarrow\quad
\Lambda_{\max}\propto\left[N_M\,(L_{\rm out}-L_{\rm in})/\langle p_{N_1}\rangle\right]^{1/6}m_{N_1}^{2/3},
\label{eq:Lmax_deg}
\end{equation}
at fixed production branching fraction and photon acceptance. The upper edge therefore rises with $m_{N_1}$, more
slowly where light-meson channels close, and depends only weakly on the exposure: the factor of $600$ between the SHiP
and NA62 exposures translates into a factor $600^{1/6}\simeq3$ in $\Lambda$, close to the ratio of their reaches at
$m_{N_1}=0.1\,\mathrm{GeV}$, with the remainder due to the different multiplicities and angular acceptances. The steps in the
upper edges occur at the kinematic endpoints $m_{N_1}=m_M/2$ of the pair channels, most visibly at the $J/\psi$
endpoint ($1.55\,\mathrm{GeV}$), where the reach drops to the level supported by heavier mesons.

\paragraph{Lower edge.} At small $\Lambda$, the HNLs decay before reaching the detector, and the signal is suppressed
by $\exp(-L_{\rm in}/L_{N_1})$. Because the production yield enters only logarithmically, the edge is fixed
by $L_{N_1}\sim L_{\rm in}$. Since $L_{N_1}\propto\Lambda^4\,p_{N_1}/m_{N_1}^4$, this gives
$\Lambda_{\min}\propto m_{N_1}\,(L_{\rm in}/\langle p_{N_1}\rangle)^{1/4}$, a diagonal edge that grows linearly with $m_{N_1}$. The quarter power explains why the lower edges of the four experiments nearly coincide.
FACET, which combines TeV-scale momenta with the shortest LHC baseline, has the lowest edge and probes the shortest lifetimes, while NA62, with
lower momenta and a longer baseline, has the highest.

The regions close where the two edges meet, or at the endpoint of the heaviest contributing pair channel.
At $\Lambda=10^4\,\mathrm{GeV}$, the benchmarks of Sec.~\ref{sec:kinematics} lie in the long-lifetime part of the region
($m_{N_1}=0.01\,\mathrm{GeV}$), near its center ($0.1\,\mathrm{GeV}$), and below the lower edge ($1\,\mathrm{GeV}$), in agreement with
Fig.~\ref{fig:kin_decay_prob}.

\paragraph{Comparison of the experiments.} SHiP achieves the highest sensitivity, reaching $\Lambda\simeq1.0\times10^6\,\mathrm{GeV}$ at $m_{N_1}=1\,\mathrm{GeV}$ and extending to $m_{N_1}\simeq4.6\,\mathrm{GeV}$ through
$\Upsilon\to N_1N_2$. This reflects its large number of protons on target, wide angular acceptance, and long
decay volume close to the target. NA62 peaks near $\Lambda\simeq2.6\times10^5\,\mathrm{GeV}$ and closes at the $J/\psi$ endpoint ($m_{N_1}\simeq1.5\,\mathrm{GeV}$). FASER2 and FACET both reach $\Lambda\simeq2\times10^5\,\mathrm{GeV}$ near $m_{N_1}=1\,\mathrm{GeV}$; FASER2 closes at the $J/\psi$ endpoint, whereas FACET extends to $m_{N_1}\simeq3.8\,\mathrm{GeV}$, where its lower edge, the lowest of the four, meets the upper edge from $\Upsilon\to N_1N_2$. Although both
detectors see the same LHC production spectrum, FACET exceeds FASER2 over the entire common mass range, with a reach in $\Lambda$ larger by up to about $20\%$: its
annular acceptance covers roughly six times the solid angle (Appendix~\ref{app:spectra}), and its relatively longer decay
volume ($L_{\rm out}/L_{\rm in}\simeq1.18$ versus $1.03$) gives a peak decay probability about four times larger
(Sec.~\ref{sec:kinematics}). This gain is partially offset because FACET accepts larger angles and therefore softer HNLs, so the common $100\,\mathrm{GeV}$ threshold removes a larger fraction of its photons. Despite the higher center-of-mass energy, the LHC detectors are less sensitive than
SHiP across this mass range because SHiP produces several thousand times more light mesons (Sec.~\ref{sec:multiplicity}) and
has a larger decay probability than the shorter, more distant LHC detectors (Fig.~\ref{fig:kin_decay_prob}).

\paragraph{Dominant parent mesons.} The surrounding panels of Fig.~\ref{fig:reach_scenario1} show which parent meson supplies the largest share of $N_{\rm events}$ at each point inside the sensitivity regions. At SHiP and NA62, the upper reach follows the light-meson hierarchy $\pi^0 \to \eta \to \omega \to \phi \to J/\psi$ as each pair-production channel closes at $m_M/2$, with $\Upsilon$ taking over at SHiP above $1.55\,\mathrm{GeV}$. Along the short-lifetime lower edge, heavier mesons ($\omega$ and $J/\psi$) dominate even at low $m_{N_1}$ because they produce harder HNLs that survive to $L_{\rm in}$. At the LHC, the $100\,\mathrm{GeV}$ photon threshold suppresses the softer $\pi^0$ and $\eta$ spectra: FASER2 is governed by $\omega$ below $m_\omega/2$ and $J/\psi$ above (with $J/\psi$ along the lower edge), whereas FACET's off-axis acceptance selects higher transverse momenta populated primarily by $J/\psi$ across nearly its entire reach, with $\Upsilon$ extending the coverage above $1.55\,\mathrm{GeV}$.
\subsection{Sensitivity for non-degenerate HNLs}
\label{sec:reach_split}
\begin{figure}[tbp]
    \centering
    \includegraphics[width=0.48\linewidth]{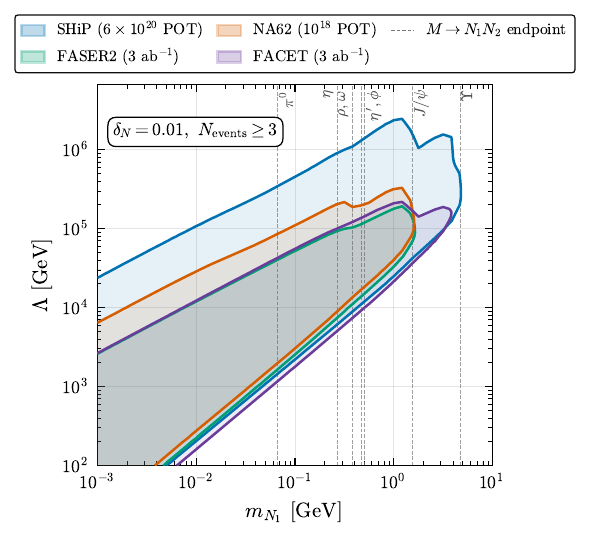}
    \includegraphics[width=0.48\linewidth]{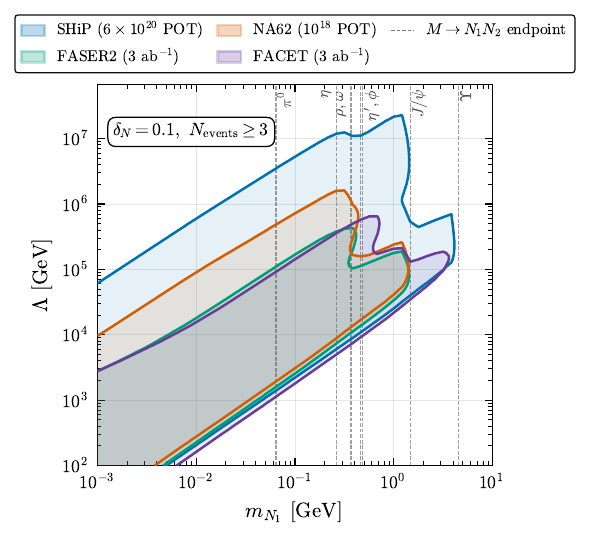}
    \includegraphics[width=0.48\linewidth]{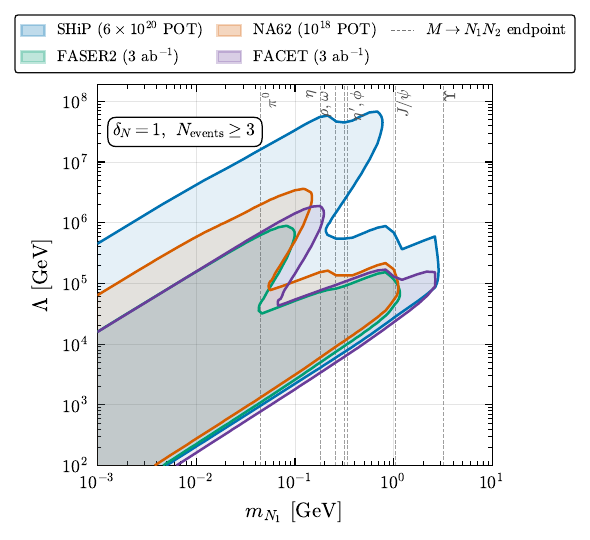}
    \caption{Sensitivity of SHiP, NA62, FASER2, and FACET to non-degenerate HNLs, for $\delta_N=0.01$ (top left), $0.1$ (top right), and $1$ (bottom), in the $(m_{N_1},\Lambda)$ plane, with all production channels $M\to N_i X_{\rm SM}$ and $M\to N_1N_2 X_{\rm SM}$, direct and cascade decays, Eq.~\eqref{eq:PN2}, and the event definition of Eq.~\eqref{eq:Nevents}. The shaded regions contain at least three signal events, for $6\times10^{20}$ POT at SHiP, $10^{18}$ POT at NA62, and $3\,\mathrm{ab}^{-1}$ at the LHC.}
    \label{fig:reach_scenario1_delta}
\end{figure}

Figure~\ref{fig:reach_scenario1_delta} shows the three-event sensitivities for $\delta_N=0.01$, $0.1$, and $1$. These
projections use the same signal-event definition as the degenerate benchmark and include direct decays together with
both cascade contributions of Eq.~\eqref{eq:PN2}. A nonzero splitting changes three ingredients: the production
thresholds, the decay pattern of $N_2$, and the energy of the transition photon.

\paragraph{Production thresholds.} For pair production $M\to N_1N_2 X_{\rm SM}$, the maximum $m_{N_1}$ decreases to $m_M/(2+\delta_N)$. The
$J/\psi$ endpoint moves from $1.55\,\mathrm{GeV}$ at $\delta_N=0$ to $1.47\,\mathrm{GeV}$ for $\delta_N=0.1$ and $1.03\,\mathrm{GeV}$ for
$\delta_N=1$, and the $\rho/\omega$ endpoint from $0.39\,\mathrm{GeV}$ to $0.37\,\mathrm{GeV}$ and $0.26\,\mathrm{GeV}$. Above an endpoint,
heavier mesons and kinematically allowed single-HNL channels can still contribute.

\paragraph{Decay pattern of $N_2$.} The crossover scale $\Lambda_{\rm cross}$ at which $N_2\to N_1\gamma$ overtakes
$N_2\to\nu\gamma$ depends only on $\delta_N$, not on $m_{N_1}$, and decreases rapidly with the splitting. For
$\delta_N=0.1$ and $1$, it lies at $1.5\times10^3$ and $170\,\mathrm{GeV}$ (Fig.~\ref{fig:BR}), well below the upper edges of the
sensitivity regions, so $N_2$ decays almost exclusively through the transition over most of the sensitive parameter space. For $\delta_N=0.01$, the crossover lies at $4.0\times10^4\,\mathrm{GeV}$, inside the sensitivity band, and the direct decay $N_2\to\nu\gamma$ remains relevant over much
of the plane.

\paragraph{Transition-photon energy.} Equation~\eqref{eq:pmin} gives the minimum $N_2$ momentum for which the
transition photon can pass the threshold. For $E_\gamma^{\rm thr}\gg E_\gamma^*$, it becomes independent of the HNL mass,
$p_{N_2}^{\min}\simeq m_{N_2}E_\gamma^{\rm thr}/(2E_\gamma^*)\simeq51$, $5.8$, and $1.3\,E_\gamma^{\rm thr}$ for
$\delta_N=0.01$, $0.1$, and $1$. For $\delta_N=0.01$, this requires $p_{N_2}\gtrsim51\,\mathrm{GeV}$ at the beam dumps and $5.1\,\mathrm{TeV}$ at FASER2 and FACET, and above $p_{N_2}^{\min}$ the
photon must still be emitted sufficiently forward. The transition photon is therefore
accepted only for the hardest $N_2$ (cf.\ Fig.~\ref{fig:kin_n1_mom}). For $\delta_N=0.1$, the threshold still removes
most transition photons at the lowest masses, where the accepted spectra are soft ($89\%$ at SHiP for
$m_{N_1}=0.01\,\mathrm{GeV}$, Sec.~\ref{sec:kinematics}), but becomes much less restrictive at higher masses, where the
spectra are harder.

\paragraph{High-$\Lambda$ extension.} Where the transition dominates and $N_2$ is long-lived, case~(iii) of
Sec.~\ref{subsec:cascade}, the in-volume transition probability is
$\simeq(L_{\rm out}-L_{\rm in})\,\Gamma(N_2\to N_1\gamma)\,m_{N_2}/(\hbar c\,p_{N_2})\propto m_{N_1}^4\delta_N^3/\Lambda^2$
for $\delta_N\ll1$. Combined with pair production, the transition-photon signal scales as
\begin{equation}
N_{\rm events}^{\rm tr}\propto N_M\,\frac{m_{N_1}^4\,\delta_N^3}{\langle p_{N_2}\rangle\,\Lambda^4}
\quad\Longrightarrow\quad
\Lambda_{\max}^{\rm tr}\propto \left[N_M/\langle p_{N_2}\rangle\right]^{1/4}\,m_{N_1}\,\delta_N^{3/4},
\label{eq:Lmax_tr}
\end{equation}
at fixed production branching fraction and photon acceptance. Compared with Eq.~\eqref{eq:Lmax_deg}, this contribution
falls more slowly with $\Lambda$, rises faster with $m_{N_1}$, and grows with $\delta_N$. It therefore produces the
high-$\Lambda$ lobes visible for $\delta_N=0.1$ and $1$. For $\delta_N=0.1$, the SHiP reach increases by more than an order of
magnitude near $1\,\mathrm{GeV}$ to $\Lambda\simeq2.3\times10^7\,\mathrm{GeV}$, while NA62 and FACET reach about $1.6\times10^6\,\mathrm{GeV}$ (near $0.3\,\mathrm{GeV}$) and $6.5\times10^5\,\mathrm{GeV}$ (near $0.6\,\mathrm{GeV}$). For $\delta_N=1$, the
enhancement extends down to the lowest masses shown, with SHiP reaching $\Lambda\simeq6.8\times10^7\,\mathrm{GeV}$ close to $0.7\,\mathrm{GeV}$. Each lobe terminates where the pair channel of its parent meson closes, most clearly at the $J/\psi$ endpoint ($1.47$ and $1.03\,\mathrm{GeV}$ for $\delta_N=0.1$ and $1$), beyond
which the reach drops back to the level supported by heavier mesons.

\paragraph{Small splitting.} For $\delta_N=0.01$, by contrast, the contours remain close to the degenerate ones. Below
$\Lambda_{\rm cross}$, the heavier state decays mainly through $N_2\to\nu\gamma$, and above it the soft transition photon
rarely passes the threshold, so the signal is carried mainly by the subsequent $N_1\to\nu\gamma$ decay. The
downstream daughter can supply the accepted photon even when the transition occurs upstream of the fiducial volume or
its photon is below threshold. Only near $1\,\mathrm{GeV}$, where the accepted $N_2$ are hardest, does the transition photon raise the reach: by a factor of about $2.4$ at SHiP ($\Lambda\simeq2.5\times10^6\,\mathrm{GeV}$) and $1.4$ at NA62, while the FASER2 and FACET reaches are unchanged. At small $\Lambda$, for all splittings, the lower edges are nearly unchanged:
both HNLs decay before the detector, and a promptly decaying $N_2$ acts as an additional source of $N_1$, case~(ii) of
Sec.~\ref{subsec:cascade}. A large transition branching fraction therefore does not by itself guarantee sensitivity:
the reach is set by the $N_2$ lifetime and by whether the transition photon passes the threshold.
Finally, the zero-background assumption warrants caution for photon-only final states, which lack a reconstructed charged-track vertex and are vulnerable to neutrino- and muon-induced backgrounds (Appendix~\ref{sec:backgrounds}). Suppressing these backgrounds relies on photon identification, pointing, timing, vetoes, and energy thresholds, and a reliable estimate of residual rates and signal efficiencies requires a dedicated detector-level simulation beyond the scope of this work. Because the event yield scales steeply with $\Lambda$, a moderate increase in the required signal count has only a mild effect on the upper reach (reducing $\Lambda_{\max}$ by a factor of $10^{1/6}\simeq1.5$ to $10^{1/4}\simeq1.8$ for a tenfold increase in required events, Appendix~\ref{sec:backgrounds}). The contours above should therefore be regarded as indicative projections assuming efficient background rejection rather than definitive experimental exclusion limits.
\section{Conclusions}
\label{sec:con}
We have studied the production and radiative decays of two Majorana HNLs coupled to the SM via dimension-five sterile--sterile and dimension-six active--sterile dipole operators in $\nu$SMEFT, in the limit of negligible active--sterile neutrino mixing. Combining two- and three-body meson-decay production with the radiative channels $N_i\to\nu\gamma$ and $N_2\to N_1\gamma$, detector geometries, and photon-energy thresholds, we have evaluated the displaced-photon sensitivities of SHiP, NA62 in beam-dump mode, FASER2, and FACET.

Compared with analyses that treat active--sterile or sterile--sterile dipole operators in isolation, keeping both operators simultaneously alters both the production mechanism and the lifetime hierarchy. Because pair production $M\to N_1N_2 X_{\rm SM}$ scales as $\Lambda^{-2}$ while single production scales as $\Lambda^{-4}$, the sterile--sterile channels dominate HNL production throughout the sensitive parameter space. In the decays, by contrast, the transition $N_2\to N_1\gamma$ overtakes $N_2\to\nu\gamma$ above a mass-independent crossover scale $\Lambda_{\rm cross}(\delta_N)$: for $\delta_N\gtrsim0.1$ the transition dominates over most of the sensitive region, whereas for $\delta_N=0.01$ the crossover lies inside it. We count each meson decay as a single signal event whenever at least one HNL decays inside the fiducial volume with a photon above threshold, retaining the kinematic correlation between the transition photon and the daughter $N_1$ in $N_2\to N_1\gamma$ followed by $N_1\to\nu\gamma$ cascades, including upstream transitions whose daughter decays inside the detector.

For degenerate HNLs ($\delta_N=0$), the signal is governed by pair production followed by $N_{1,2}\to\nu\gamma$ ($N_{\rm events}\propto\Lambda^{-6}$ at weak coupling, and $L_{N_1}\sim L_{\rm in}$ at strong coupling). SHiP achieves the broadest coverage, reaching $\Lambda\simeq1.0\times10^6\,\mathrm{GeV}$ at $m_{N_1}=1\,\mathrm{GeV}$ and extending to $m_{N_1}\simeq4.6\,\mathrm{GeV}$ via $\Upsilon\to N_1N_2$, owing to its large light-meson yield and long decay volume close to the target. NA62, FASER2, and FACET probe $\Lambda\sim10^4$--$2\times10^5\,\mathrm{GeV}$ up to $1.5$--$3.8\,\mathrm{GeV}$; FACET exceeds FASER2 across their common mass range and probes the shortest lifetimes along the lower-$\Lambda$ boundary.

A nonzero mass splitting lowers the pair-production endpoints to $m_{N_1}<m_M/(2+\delta_N)$ and opens $N_2\to N_1\gamma$. Where the transition dominates and $N_2$ is long-lived, the transition-photon yield falls only as $\Lambda^{-4}$, creating high-$\Lambda$ lobes that grow as $m_{N_1}\delta_N^{3/4}$. For $\delta_N=0.1$, the SHiP reach rises to $\Lambda\simeq2.3\times10^7\,\mathrm{GeV}$ near $1\,\mathrm{GeV}$, while NA62 and FACET reach $1.6\times10^6\,\mathrm{GeV}$ (near $0.3\,\mathrm{GeV}$) and $6.5\times10^5\,\mathrm{GeV}$ (near $0.6\,\mathrm{GeV}$); for $\delta_N=1$, the enhancement extends to the lowest masses, with SHiP reaching $\Lambda\simeq6.8\times10^7\,\mathrm{GeV}$ close to $0.7\,\mathrm{GeV}$. For $\delta_N=0.01$, however, the transition photon is soft and rarely passes the detector threshold, so the reach stays close to the degenerate case, demonstrating that a large transition branching fraction alone does not guarantee sensitivity.

Taken together, displaced-photon searches at beam-dump and far-forward facilities can probe dipole-coupled HNLs at scales of $10^6\,\mathrm{GeV}$ ($\delta_N=0$) and above $10^7\,\mathrm{GeV}$ ($\delta_N\geq0.1$) for unit Wilson coefficients ($|\alpha_{NB}^{21}|=d_{\mathcal B}=d_{\mathcal W}=1$) without relying on active--sterile mixing. Two caveats bound these projections. First, in weakly coupled UV completions where the dipole operators are loop-generated, the masses of the new states lie below $\Lambda$, by $\sim 16\pi^2$ for the dimension-five operator and $\sim 4\pi$ for the dimension-six operators. The sterile--sterile coupling is then suppressed relative to the active--sterile one, which shifts the balance between pair and single production and between the $N_2\to N_1\gamma$ and $N_2\to\nu\gamma$ channels. Second, because photon-only final states lack a reconstructed charged-track vertex, both the assumed photon-energy thresholds and the zero-background projections should be revisited once dedicated detector-level photon background studies become available.
\begin{acknowledgments}
S.K.A. is supported by JST SPRING, Grant Number JPMJSP2119. The work of S.M. is supported by KIAS Individual Grants (PG086002) at Korea Institute for Advanced Study.
\end{acknowledgments}
\appendix
\section{Longitudinal cascade integrals}
\label{app:cascade}

In this appendix we evaluate the geometric factors $\mathcal{P}_{\rm before}$ and $\mathcal{P}_{\rm inside}$ that
enter the cascade contributions of Eqs.~\eqref{eq:Pbefore} and~\eqref{eq:Pinside}, together with the in-volume decay
probability $P_{N_2}^{\rm decay}$ of Eq.~\eqref{eq:PNi_decay}. For a given $N_2$ sample and photon emission angle
$\theta^*$, the decay lengths $L_{N_2}$ and $L_{N_1}(\theta^*)$ of Eqs.~\eqref{eq:Ldecay} and~\eqref{eq:cascade_kin}
are fixed, so the longitudinal integrals over the decay densities of Eq.~\eqref{eq:pdensity} can be done
analytically. With
\begin{equation}
\kappa\equiv\frac{1}{L_{N_2}}-\frac{1}{L_{N_1}},\qquad
I(a,b)\equiv\frac{e^{-\kappa a}-e^{-\kappa b}}{\kappa},
\end{equation}
we obtain
\begin{align}
\mathcal{P}_{\rm before}&=\int_0^{L_{\rm in}}\!dx\,p_{N_2}(0,x)\int_{L_{\rm in}}^{L_{\rm out}}\!dy\,p_{N_1}(x,y)
=\left[e^{-L_{\rm in}/L_{N_1}}-e^{-L_{\rm out}/L_{N_1}}\right]\frac{I(0,L_{\rm in})}{L_{N_2}},
\label{eq:Pbefore_closed}\\
P_{N_2}^{\rm decay}&=\int_{L_{\rm in}}^{L_{\rm out}}\!dx\,p_{N_2}(0,x)
=e^{-L_{\rm in}/L_{N_2}}-e^{-L_{\rm out}/L_{N_2}},
\label{eq:PN2decay_closed}\\
\mathcal{P}_{\rm inside}&=\int_{L_{\rm in}}^{L_{\rm out}}\!dx\,p_{N_2}(0,x)\int_{x}^{L_{\rm out}}\!dy\,p_{N_1}(x,y)
=P_{N_2}^{\rm decay}-e^{-L_{\rm out}/L_{N_1}}\,\frac{I(L_{\rm in},L_{\rm out})}{L_{N_2}},
\label{eq:Pinside_closed}
\end{align}
where $I(a,b)=b-a$ for $\kappa=0$, that is, for $L_{N_1}=L_{N_2}$. The first factor in Eq.~\eqref{eq:Pbefore_closed} is the
in-volume decay probability of an $N_1$ produced at the origin, while $I(0,L_{\rm in})/L_{N_2}$ averages over the $N_2$
decay point $x<L_{\rm in}$, accounting both for the survival of $N_2$ up to $x$ and for the shorter distance the
daughter has to travel.
Equation~\eqref{eq:Pinside_closed} is the probability for both decays to occur inside the volume: $N_2$ decays in the
fiducial region, minus the configurations in which its daughter escapes beyond $L_{\rm out}$.

Inserting these expressions into Eqs.~\eqref{eq:Pbefore} and~\eqref{eq:Pinside}, the cascade term of
Eq.~\eqref{eq:PN2} becomes, for each $N_2$ sample,
\begin{equation}
\frac{1}{2}\int_{-1}^{1}d\cos\theta^*\left\{P_{N_1}^{E_\gamma}(\theta^*)\Big[\mathcal{P}_{\rm before}(\theta^*)
+\big(1-\Theta_\gamma(\theta^*)\big)\mathcal{P}_{\rm inside}(\theta^*)\Big]+\Theta_\gamma(\theta^*)\,P_{N_2}^{\rm decay}\right\},
\end{equation}
where the $\theta^*$ dependence enters through $L_{N_1}$, $P_{N_1}^{E_\gamma}$, and $\Theta_\gamma$ only. The remaining
one-dimensional integral over $\cos\theta^*$ is carried out numerically.

These closed forms also make the limiting cases of Sec.~\ref{subsec:cascade} explicit. For a prompt transition,
$L_{N_2}\ll L_{\rm in},L_{N_1}$, one has $\kappa L_{N_2}\to1$ and $I(0,L_{\rm in})/L_{N_2}\to1$, so that
$\mathcal{P}_{\rm before}\to e^{-L_{\rm in}/L_{N_1}}-e^{-L_{\rm out}/L_{N_1}}$, while $P_{N_2}^{\rm decay}$ and
$\mathcal{P}_{\rm inside}$ are exponentially suppressed; this is case~(ii). For a long-lived $N_2$,
$L_{N_2}\gg L_{\rm out}$, all three quantities are proportional to $1/L_{N_2}$, which is case~(iii).
\section{Meson and HNL production distributions}
\label{app:spectra}

This appendix gives the production-level distributions underlying the benchmark discussion of
Sec.~\ref{sec:kinematics}: the angle--momentum distributions of the parent mesons and of the produced $N_1$, together with the
fractions accepted by each detector, for $m_{N_1}=0.01$, $0.1$, and $1\,\mathrm{GeV}$ at $\Lambda=10^4\,\mathrm{GeV}$. All
distributions are taken from the same simulation used for the sensitivity
estimates, with the detector geometries and exposures of
Table~\ref{tab:detectors}.

\begin{figure}[tbp]
    \centering
    \includegraphics[width=0.9\linewidth]{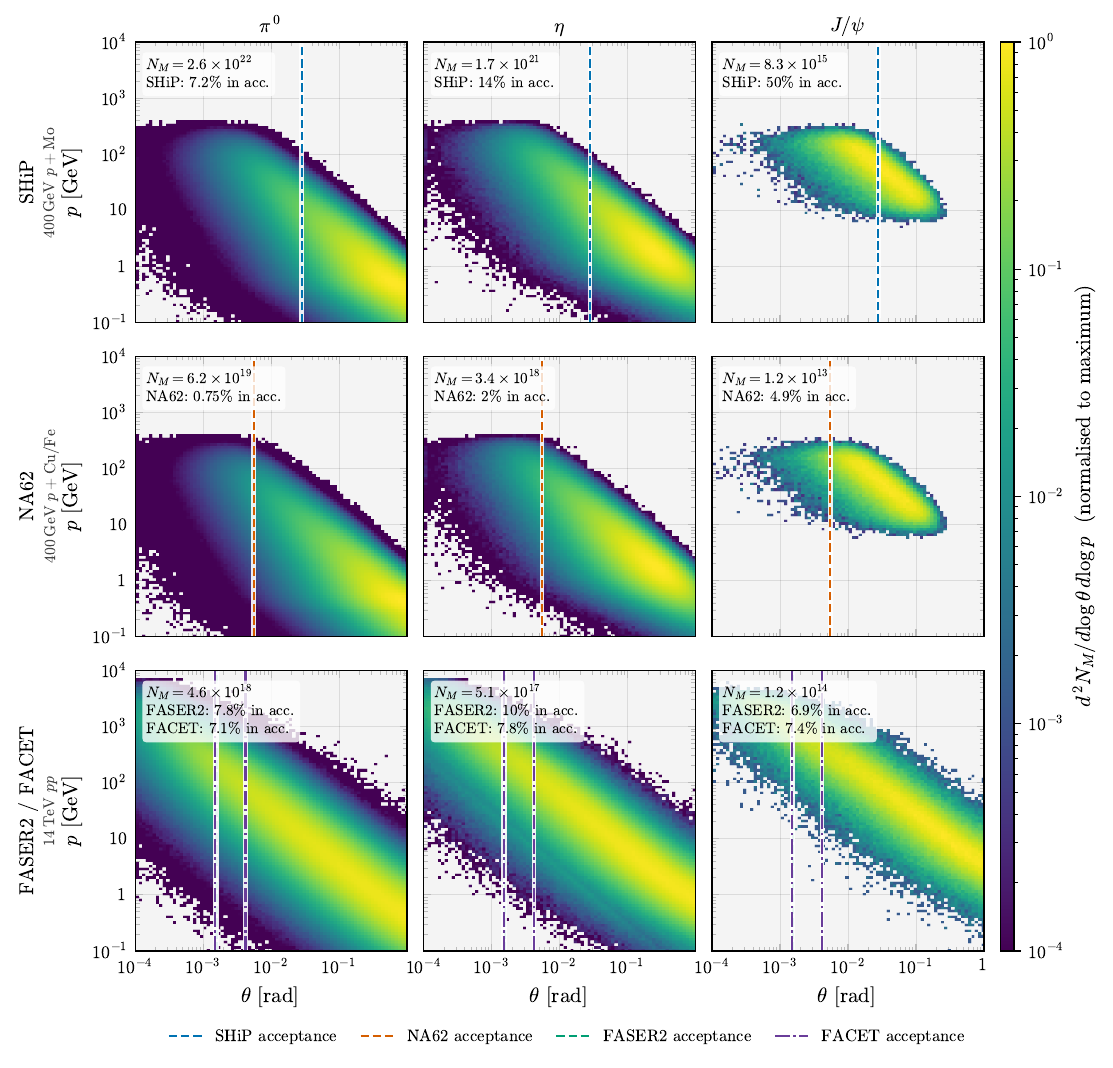}
    \caption{Angle--momentum distributions of the parent mesons $\pi^0$, $\eta$, and $J/\psi$ at production,
    $d^2N_M/d\log\theta\,d\log p$. Each panel is normalized to its own maximum. Rows: SHiP and NA62 ($400\,\mathrm{GeV}$
    protons on target, $6\times10^{20}$ and $10^{18}$ POT) and the LHC at $\sqrt{s}=14\,\mathrm{TeV}$ with
    $3\,\mathrm{ab}^{-1}$, which FASER2 and FACET share. Dashed vertical lines mark the geometric acceptance of
    each detector: $\theta<28\,\mathrm{mrad}$ (SHiP), $\theta<5.5\,\mathrm{mrad}$ (NA62), $\theta<1.56\,\mathrm{mrad}$ (FASER2), and
    $1.5<\theta<4.17\,\mathrm{mrad}$ (FACET). Each panel gives the total number of mesons $N_M$ and the fraction inside each
    acceptance.}
    \label{fig:kin_mesons}
\end{figure}
Figure~\ref{fig:kin_mesons} shows the joint angle--momentum distributions of the parent mesons $\pi^0$, $\eta$, and $J/\psi$ for SHiP, NA62, and the LHC production environment shared by FASER2 and FACET. Each panel is normalized to its own maximum to show the spectral shape, so the color scales cannot be compared between panels; the total meson yield and accepted fraction are quoted inside each panel. The meson yields are obtained from the binned production cross sections $\sigma_{M}(\theta,p)$ of each generator as $N_M(\theta,p)=\sigma_M(\theta,p)\,\mathcal{L}$, where $\mathcal{L}=N_{\rm POT}/\sigma_{\rm inel}(p\,A)$ at the beam dumps. The quoted acceptance fraction is
\begin{equation}
\epsilon_{\rm acc}^M=\frac{\sum_{\theta,p}N_M(\theta,p)\,\Theta_{\rm acc}(\theta)}{\sum_{\theta,p}N_M(\theta,p)},
\end{equation}
with $\Theta_{\rm acc}(\theta)=1$ for $\theta<\theta_{\max}$ (and $\theta>\theta_{\min}$ for FACET).

The distributions exhibit a clear correlation between momentum and polar angle: higher-momentum mesons are emitted closer to the beam axis, whereas lower-momentum mesons populate larger angles. At SHiP and NA62, light-meson spectra have a large low-momentum component at wide angles, while $J/\psi$ production peaks at tens to hundreds of GeV. At the LHC, the spectra extend to several TeV, providing an energetic forward component despite the narrow angular coverage of FASER2 and FACET.

Comparing the quoted acceptance fractions illustrates the role of detector geometry. SHiP accepts $7.2\%$ of $\pi^0$ and rises to $50\%$ for $J/\psi$, reflecting a general feature of fixed-target collisions: heavier mesons have smaller center-of-mass velocities and are carried forward by the boost. NA62's narrower cone reduces these fractions by roughly an order of magnitude. At the LHC, FASER2 and FACET accept comparable fractions ($7$--$10\%$) across all three species: although FACET's annulus ($1.5<\theta<4.17\,\mathrm{mrad}$) covers about six times the solid angle of the FASER2 cone ($\theta<1.56\,\mathrm{mrad}$), the forward meson flux falls with angle. These acceptance fractions refer to the parent-meson directions; the HNL acceptance also includes the decay kinematics.
\begin{figure}[tbp]
    \centering
    \includegraphics[width=0.9\linewidth]{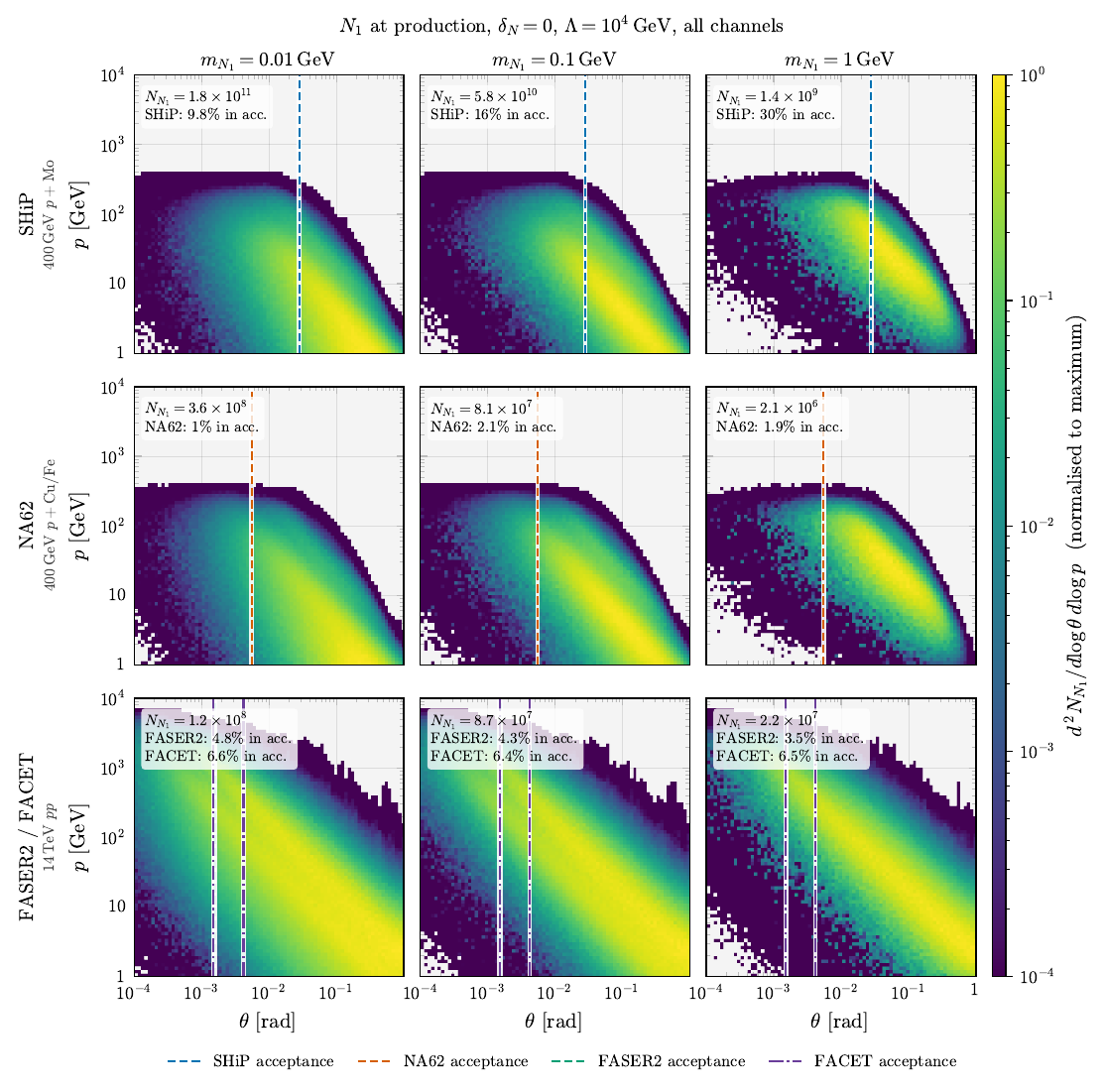}
    \caption{Angle--momentum distribution of $N_1$ at production, summed over all meson-decay channels ($M\to N_1 X_{\rm SM}$ and $M\to N_1N_2 X_{\rm SM}$), for
    $m_{N_1}=0.01$, $0.1$, and $1\,\mathrm{GeV}$ at $\Lambda=10^4\,\mathrm{GeV}$ and $\delta_N=0$. Rows,
    normalization, and acceptance lines are as in Fig.~\ref{fig:kin_mesons}. Each panel gives the total $N_1$
    yield (all angles and momenta) and the fraction inside each detector's acceptance; the maps show $p_{N_1}>1\,\mathrm{GeV}$. For FACET, two lines mark the inner and outer edges of the acceptance.}
    \label{fig:kin_n1}
\end{figure}
Figure~\ref{fig:kin_n1} presents the angle--momentum distributions of $N_1$ at production, summed over all meson-decay channels, for $m_{N_1}=0.01$, $0.1$, and $1\,\mathrm{GeV}$ at $\Lambda=10^4\,\mathrm{GeV}$. The maps display $p_{N_1}>1\,\mathrm{GeV}$, while the yields and accepted fractions quoted in each panel include all momenta. The $N_1$ distribution folds the meson spectra with the decay kinematics:
\begin{equation}
N_{N_1}(\theta,p)=\sum_M\sum_{X}\int d\Phi_M\,N_M(\theta_M,p_M)\,\frac{d{\rm BR}(M\to N_1X)}{d\Phi_M}\,\delta\big(\theta-\theta_{N_1}\big)\,\delta\big(p-p_{N_1}\big),
\label{eq:NN1}
\end{equation}
where $X=\nu$ ($V^0$), $\gamma\nu$ ($P^0$), $\ell^\pm\gamma$ ($P^\pm$), $N_2$ ($V^0$), or $\gamma N_2$ ($P^0$), $d\Phi_M$ denotes the decay phase space in the meson rest frame, and $(\theta_{N_1},p_{N_1})$ are the lab-frame angle and momentum of $N_1$ after boosting. The total yield is $\sum_M N_M\,[{\rm BR}(M\to N_1 X_{\rm SM})+{\rm BR}(M\to N_1N_2 X_{\rm SM})]$; at $\Lambda=10^4\,\mathrm{GeV}$, the sterile--sterile channels ($\propto\Lambda^{-2}$) exceed single production ($\propto\Lambda^{-4}$) by more than three orders of magnitude (Sec.~\ref{sec:multiplicity} and Fig.~\ref{fig:fXBR}).

\begin{figure}[tbp]
    \centering
    \includegraphics[width=0.72\linewidth]{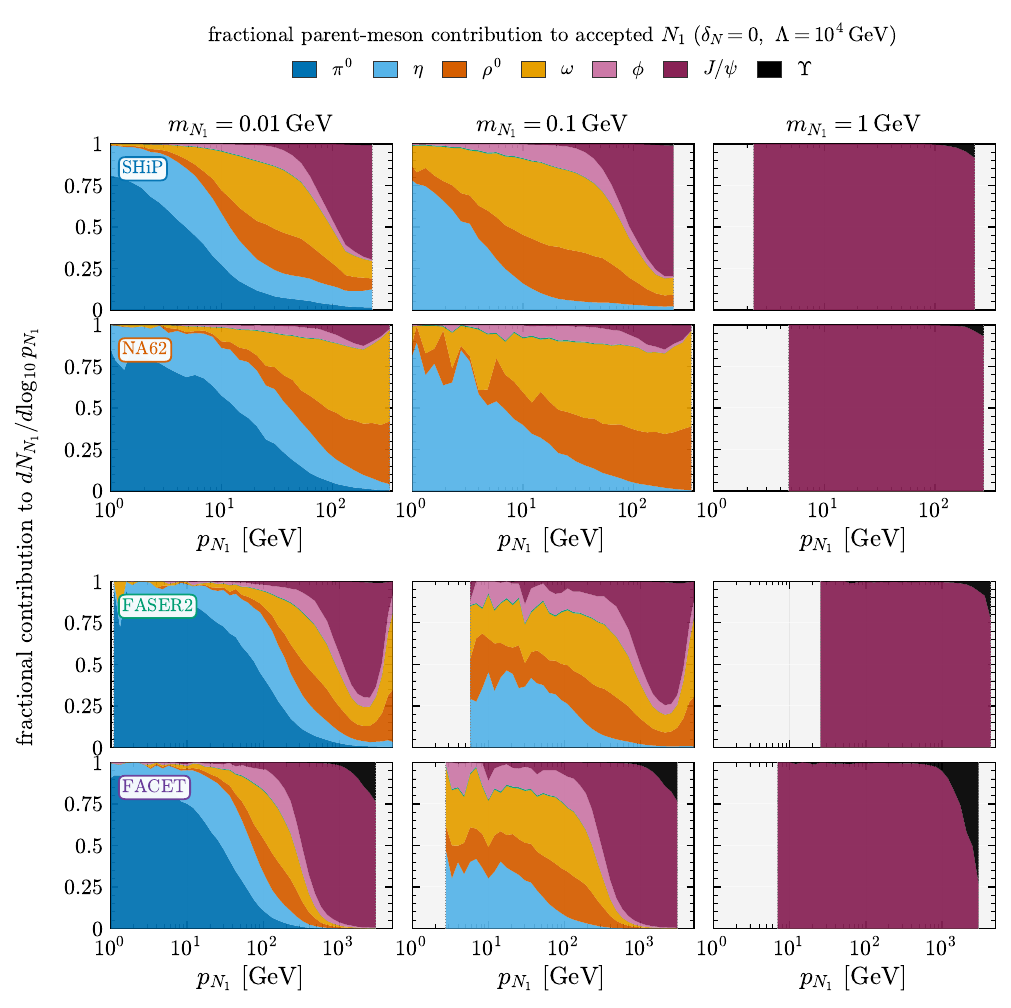}
    \caption{Fractional parent-meson contribution to the accepted $N_1$ momentum spectrum $dN_{N_1}/d\log_{10}p_{N_1}$ at SHiP, NA62, FASER2, and FACET (rows from top to bottom), for $m_{N_1}=0.01$, $0.1$, and $1\,\mathrm{GeV}$ at $\Lambda=10^4\,\mathrm{GeV}$ and $\delta_N=0$, using the meson color palette of Fig.~\ref{fig:fXBR}. The SPS rows (SHiP, NA62) span $1$--$350\,\mathrm{GeV}$ and the LHC rows (FASER2, FACET) span $1$--$5000\,\mathrm{GeV}$; momentum bins where the total spectrum lies below $10^{-3}$ of the panel peak are masked.}
    \label{fig:kin_meson_frac}
\end{figure}

The $N_1$ distributions inherit the angle--momentum correlation of Fig.~\ref{fig:kin_mesons}. Increasing $m_{N_1}$ suppresses phase space and progressively closes light-meson channels: between $0.01$ and $1\,\mathrm{GeV}$, the total $N_1$ yield drops by factors of about $130$ at SHiP and $170$ at NA62, but only by a factor of about $5$ at the LHC because heavy mesons contribute a larger share there. At the same time, SHiP's accepted fraction grows from $9.8\%$ to $30\%$ as production shifts toward forward-boosted heavy mesons, whereas the NA62, FASER2, and FACET accepted fractions remain within $1$--$2\%$, $3.5$--$4.8\%$, and $6.4$--$6.6\%$, respectively. The resulting accepted momentum spectra are shown in Fig.~\ref{fig:kin_n1_mom}, and the decay probabilities and photon spectra in Sec.~\ref{sec:kinematics}. To show which parent mesons populate the low- and high-momentum parts of those spectra, Fig.~\ref{fig:kin_meson_frac} displays the fractional contribution of each meson species to $dN_{N_1}/d\log_{10}p_{N_1}$ for all four detectors. At $m_{N_1}=0.01\,\mathrm{GeV}$, light neutral pseudoscalars ($\pi^0$, $\eta$) dominate the soft peak while vector mesons ($\rho^0$, $\omega$, $\phi$) and $J/\psi$ take over at higher momenta; at $m_{N_1}=0.1\,\mathrm{GeV}$ the $\pi^0$ channel is closed, and at $m_{N_1}=1\,\mathrm{GeV}$ $J/\psi$ dominates across the full accepted range, with $\Upsilon$ entering at the highest momenta.

\section{Backgrounds and their suppression}
\label{sec:backgrounds}

The sensitivity projections in Sec.~\ref{sec:results}
assume negligible backgrounds, so that three signal events
correspond to the $95\%$~CL exclusion reach. While this assumption is
standard in phenomenological long-lived-particle
studies~\cite{Barducci:2024nvd,Barducci:2023hzo,Jodlowski:2020vhr,Dienes:2023uve},
near-zero backgrounds have been demonstrated primarily for final states with at least two charged tracks, where a displaced vertex can be reconstructed. Because our signal consists of one or more photons without charged tracks, background rejection is more demanding. Below, we summarize the main background sources, suppression strategies, experiment-specific caveats, and the effect of nonzero backgrounds on our reach.

\paragraph{Generic backgrounds and existing veto systems.}

At beam-dump and far-forward experiments, dense shielding, magnets, and rock absorb primary hadrons and photons, leaving three main background classes:

\begin{enumerate}

\item \emph{Muon-induced backgrounds.}
Muons from meson decays can penetrate the shielding and interact in material around the decay volume, producing neutral hadrons ($K_L$, $K_S$, $\Lambda$, neutrons) that enter the fiducial region undetected. At NA62 in beam-dump mode, halo muons from pion decays in the TAX collimators are deflected by dipole magnets, while interactions of surviving muons produce the prompt background~\cite{NA62:2023qyn}. At SHiP, an active magnetic muon shield suppresses the muon flux; the design study estimated $\sim2\times10^{8}$ muon deep-inelastic scattering (DIS) interactions near the decay vessel over the full run, with zero simulated events surviving the charged-track selection (upper limit $6\times10^{-4}$ events)~\cite{SHiP:2021nfo}.

\item \emph{Neutrino-induced backgrounds.}
Neutrinos bypass magnetic shielding and upstream vetoes, interacting via charged- and neutral-current scattering in residual gas, vessel walls, or detector material. At SHiP, roughly $3.5\times10^{7}$ neutrino interactions are expected near the decay volume, mostly in the vessel walls~\cite{SHiP:2021nfo}. At the LHC, multi-TeV forward neutrinos interacting in or near the calorimeter are the primary background to photon searches~\cite{FASER:2024bbl}.

\item \emph{Combinatorial and non-collision backgrounds.}
Accidental coincidences of unrelated muons, cosmic rays, and beam--gas interactions can mimic a signal, and are suppressed by timing and pointing to the target or interaction point. At SHiP, timing alone reduces accidental muon pairs from $\sim10^{8}$ to $10^{-2}$~\cite{SHiP:2021nfo}. In NA62's dimuon search with $1.4\times10^{17}$ POT, accidentals were the dominant background at $0.016\pm0.002$ expected events~\cite{NA62:2023qyn}.

\end{enumerate}

Dedicated veto systems suppress these backgrounds to negligible levels for charged-particle final states. SHiP surrounds its helium-filled decay volume with a Surrounding Background Tagger (SBT) and an Upstream Background Tagger (UBT)~\cite{Climescu:2026omx,SHiP:2025ows}. NA62 combines the upstream ANTI0 hodoscope, large-angle photon vetoes (LAV), and the downstream MUV3 muon detector; it observed one candidate event ($2.4\sigma$ global significance, expected background $0.016\pm0.002$) in its $\mu^+\mu^-$ search~\cite{NA62:2023qyn} and zero candidates in its $e^+e^-$ search~\cite{NA62:2023nhs}. FACET places its $18\,\mathrm{m}$-long high-vacuum decay volume inside an enlarged LHC beam pipe behind at least $50\,\mathrm{m}$ of magnetized iron and an upstream hodoscope~\cite{Cerci:2021nlb}. FASER2 relies on intervening rock, magnets, charged-particle vetoes, and precision timing~\cite{Feng:2022inv,FASER:2024bbl}.

\paragraph{Photon-specific backgrounds.}

Because a single displaced photon does not reconstruct a decay vertex~\cite{SHiP:2021nfo}, five additional background channels must be controlled:

\begin{enumerate}

\item \emph{Neutrino interactions.}
Electron-neutrino charged-current scattering and neutrino--electron elastic scattering in or near the calorimeter produce isolated electrons whose showers mimic photons, while neutral-current interactions can produce neutral pions. In the FASER diphoton search ($57.7\,\mathrm{fb}^{-1}$, calorimeter energy $>1.5\,\mathrm{TeV}$, plus preshower cuts), the expected background was $0.44\pm0.39$ events, almost entirely from neutrinos~\cite{FASER:2024bbl}. Scaling to the larger volume and $3\,\mathrm{ab}^{-1}$ exposure of FASER2 makes neutrino backgrounds a leading concern at the $100\,\mathrm{GeV}$ threshold adopted here.

\item \emph{Photons from $\pi^0$ decays.}
Neutral pions from neutrino or muon interactions (including coherent $\nu A\to\nu A\pi^0$ and radiative resonance decays such as $\Delta\to p\gamma,\,n\gamma$) can mimic a single photon if one photon from $\pi^0\to\gamma\gamma$ misses acceptance, falls below threshold, or merges with its partner. The minimum opening angle $\theta_{\gamma\gamma}^{\min}\simeq2m_{\pi^0}/E_{\pi^0}$ shrinks from $\sim27\,\mathrm{mrad}$ at $E_{\pi^0}=10\,\mathrm{GeV}$ to $\sim0.3\,\mathrm{mrad}$ at $E_{\pi^0}=1\,\mathrm{TeV}$, making photon separation easier at SHiP and NA62 than at FASER2 and FACET, where boosted $\pi^0$ showers can overlap.

\item \emph{Decays of neutral hadrons.}
Neutral kaons and hyperons ($K_{L,S}\to\pi^0\pi^0$, $K_L\to3\pi^0$, $K_L\to\gamma\gamma$, $\Lambda\to n\pi^0$) produced in muon interactions can mimic single- or multi-photon signals if some decay products escape detection. Upstream and surrounding vetoes tag the parent muon interaction, while pointing and invariant-mass cuts provide further rejection.

\item \emph{Muon-induced photons.}
Muon bremsstrahlung near the decay volume or calorimeter mimics a signal if the muon evades the veto. At FASER, single-layer veto inefficiencies are below $10^{-5}$, leaving muon-induced photons subdominant to neutrino backgrounds~\cite{FASER:2024bbl}.

\item \emph{Hadronic showers.}
Neutrons and $K_L$ reaching the calorimeter can initiate showers resembling electromagnetic deposits; shower-shape, preshower, and hadronic-calorimeter information separate them from photons.

\end{enumerate}

\paragraph{Suppression strategies and experiment-specific caveats.}

Four handles target these photon backgrounds:
\begin{itemize}
\item \emph{Photon pointing:} photons from boosted HNL decays lie within $\sim1/\gamma_{N_i}$ of the parent direction and point back to the target or interaction point within the geometric acceptance of Table~\ref{tab:detectors}, whereas secondary-interaction photons are wider. Directional measurements are provided by SHiP's SplitCal~\cite{SHiP:2021nfo}, preshower conversions at FASER~\cite{FASER:2024bbl}, and FACET's high-granularity calorimeter~\cite{Cerci:2021nlb}.
\item \emph{Photon identification:} requiring an electromagnetic shower with no incoming charged track suppresses electrons and muons, while photon conversions in a preshower reject neutrino interactions occurring deeper in the calorimeter~\cite{FASER:2024bbl,Dienes:2023uve,Dreiner:2022swd} (though interactions inside the preshower itself remain~\cite{FASER:2024bbl}).
\item \emph{Timing and vetoes:} requiring zero activity in upstream and surrounding vetoes within the spill or bunch-crossing window suppresses muon-induced, cosmic, and beam-halo backgrounds~\cite{FASER:2024bbl,SHiP:2021nfo}.
\item \emph{Energy threshold and multi-photon topology:} raising $E_\gamma^{\rm thr}$ suppresses soft neutrino and electromagnetic backgrounds at the cost of signal efficiency, especially for $N_2\to N_1\gamma$ at small $\delta_N$. The thresholds in Table~\ref{tab:detectors} are therefore benchmarks rather than optimized selections; in particular, FASER2 may require a threshold above $100\,\mathrm{GeV}$ to control neutrino backgrounds~\cite{FASER:2024bbl}. Resolvable multi-photon events from pair production or cascades offer additional rejection.
\end{itemize}

Each experiment still requires dedicated photon-only background studies. At SHiP, existing background studies focus on charged final states~\cite{SHiP:2021nfo}, so neutrino-induced $\pi^0$ production in the helium and vessel walls remains to be quantified. At NA62, upstream detectors not normally used in beam-dump analyses could supplement the existing photon and muon vetoes against halo muons~\cite{Barducci:2024nvd}. At FASER2, neutrino interactions in the preshower and calorimeter will govern the achievable threshold~\cite{FASER:2024bbl}. At FACET, proximity to the LHC beam pipe requires a full detector simulation to establish photon backgrounds~\cite{Barducci:2023hzo}; our FASER2--FACET comparison in Sec.~\ref{sec:results} assumes zero background for both.

\paragraph{Impact of backgrounds on the projected sensitivity.}

Residual backgrounds raise the required signal yield $N_{\rm req}$ for a given confidence level, but the steep $\Lambda$ scaling keeps the impact on the upper reach modest. In the long-lifetime regime, Eq.~\eqref{eq:Lmax_deg} gives $N_{\rm events}\propto\Lambda^{-6}$, so $\Lambda_{\max}\propto N_{\rm req}^{-1/6}$; where $N_2\to N_1\gamma$ dominates, Eq.~\eqref{eq:Lmax_tr} gives $\Lambda^{\rm tr}_{\max}\propto N_{\rm req}^{-1/4}$. Increasing $N_{\rm req}$ tenfold (from $3$ to $30$ events) reduces $\Lambda_{\max}$ by only $10^{1/6}\simeq1.5$ and $10^{1/4}\simeq1.8$, respectively. The lower boundary, controlled by $e^{-L_{\rm in}/L_N}$, depends only logarithmically on $N_{\rm req}$ and shifts even less. The qualitative features of Figs.~\ref{fig:reach_scenario1} and~\ref{fig:reach_scenario1_delta}---including the high-$\Lambda$ lobes for $\delta_N\gtrsim0.1$---therefore hold under moderate backgrounds, provided the photon-selection efficiency remains high. A quantitative background estimate requires full particle-transport and detector-response simulations beyond the scope of this work, so our contours should be interpreted as indicative projections assuming efficient background suppression.

\bibliographystyle{utphys}
\bibliography{ref}
\end{document}